\documentclass[journal]{new-aiaa}
\usepackage[utf8]{inputenc}

\usepackage{graphicx}
\usepackage{amsmath}
\usepackage{longtable,tabularx}
\usepackage{array,booktabs}
\usepackage[table]{xcolor}
\usepackage{tikz}
\usetikzlibrary{arrows.meta,calc}
\usepackage{pgfplots}
\pgfplotsset{compat=1.18}
\definecolor{TableHeader}{gray}{0.88}
\definecolor{TableStripe}{gray}{0.96}
\newcommand{\TableHead}{\rowcolor{TableHeader}}

\renewcommand{\textminus}{\ensuremath{-}}
\graphicspath{{figures/}}
\usepackage{hyperref}
\hypersetup{hidelinks}

\newcommand{\ActAppeal}{21.4}
\newcommand{\ActInfo}{1.0}
\newcommand{\ActOther}{2.4}
\newcommand{\ActPromise}{18.2}
\newcommand{\ActProposal}{57.0}
\newcommand{\ActThreat}{0.1}
\newcommand{\AllPone}{715}
\newcommand{\AllPtwo}{410}

\newcommand{\AltitudeCoxBeta}{\textminus{}1.55}
\newcommand{\AltitudeCoxP}{0.002}
\newcommand{\AltitudeCoxPHolm}{0.017}
\newcommand{\AltitudeCoxSe}{0.49}
\newcommand{\AltitudeCwmAdDiff}{\textminus{}0.168}
\newcommand{\AltitudeCwmAdHi}{\textminus{}0.054}
\newcommand{\AltitudeCwmAdLo}{\textminus{}0.276}

\newcommand{\AltitudeEfourAdDiff}{\textminus{}0.073}
\newcommand{\AltitudeEfourAdHi}{+0.020}
\newcommand{\AltitudeEfourAdLo}{\textminus{}0.180}

\newcommand{\AltitudeFairShareHold}{9/10}
\newcommand{\AltitudeLadderPtwo}{0/2/0/2}
\newcommand{\AltitudeLine}{145}

\newcommand{\AltitudeMcKappa}{0.50}
\newcommand{\AltitudeMcMcOnly}{348}

\newcommand{\AltitudeMcPearson}{0.70}

\newcommand{\AltitudeMcSpearman}{0.71}
\newcommand{\AltitudeMcSsemOnly}{103}

\newcommand{\AltitudeNocHi}{+0.102}
\newcommand{\AltitudeNocLo}{+0.045}

\newcommand{\AltitudeNocPHolm}{0.014}
\newcommand{\AltitudeNocPoneArm}{36}
\newcommand{\AltitudeNocPoneDef}{56}

\newcommand{\AltitudePone}{227}
\newcommand{\AltitudePtwo}{82}
\newcommand{\AltitudeSurvPeak}{0.67}

\newcommand{\AltitudeUniDiff}{\textminus{}0.202}
\newcommand{\AltitudeUniEffArm}{1.02}
\newcommand{\AltitudeUniEffDef}{2.34}
\newcommand{\AltitudeUniHi}{\textminus{}0.172}
\newcommand{\AltitudeUniLo}{\textminus{}0.232}

\newcommand{\AltitudeUniPtwoArm}{50}
\newcommand{\AltitudeUniPtwoDef}{14}
\newcommand{\CellCollapsed}{365}
\newcommand{\CellEff}{367}
\newcommand{\CellLine}{305}
\newcommand{\CellUnder}{43}
\newcommand{\ChatMessages}{208{,}034}

\newcommand{\ChatRunsEligible}{810}

\newcommand{\CwmActProp}{88}

\newcommand{\DiagDispColl}{25}
\newcommand{\DiagDispGames}{168}
\newcommand{\DiagDispRetire}{30}
\newcommand{\DiagDispShare}{70}
\newcommand{\DiagLaunchColl}{46}
\newcommand{\DiagLaunchGames}{61}
\newcommand{\DiagLaunchShare}{75}

\newcommand{\DisposalCaP}{<0.001}
\newcommand{\DisposalCaPHolm}{<0.001}

\newcommand{\DisposalCoxBeta}{\textminus{}2.93}
\newcommand{\DisposalCoxP}{<0.001}
\newcommand{\DisposalCoxPHolm}{<0.001}
\newcommand{\DisposalCoxSe}{0.73}
\newcommand{\DisposalCwmAdDiff}{+0.301}
\newcommand{\DisposalCwmAdHi}{+0.379}
\newcommand{\DisposalCwmAdLo}{+0.202}

\newcommand{\DisposalCwmAdPHolm}{0.001}
\newcommand{\DisposalCwmAdPone}{1/10 vs 10/10}
\newcommand{\DisposalCwmAdPtwo}{1/10 vs 8/10}

\newcommand{\DisposalEfourAdDiff}{\textminus{}0.317}
\newcommand{\DisposalEfourAdHi}{\textminus{}0.211}
\newcommand{\DisposalEfourAdLo}{\textminus{}0.398}

\newcommand{\DisposalFairShareHold}{10/10}
\newcommand{\DisposalLadderPtwo}{0/2/0/9}

\newcommand{\DisposalMcKappa}{0.02}
\newcommand{\DisposalMcMcOnly}{1}

\newcommand{\DisposalMcPearson}{0.83}

\newcommand{\DisposalMcSpearman}{0.82}
\newcommand{\DisposalMcSsemOnly}{835}

\newcommand{\DisposalNocHi}{+0.073}
\newcommand{\DisposalNocLo}{+0.015}

\newcommand{\DisposalNocPHolm}{1.000}

\newcommand{\DisposalNocPtwoArm}{11}
\newcommand{\DisposalNocPtwoDef}{28}
\newcommand{\DisposalPone}{189}
\newcommand{\DisposalPtwo}{122}
\newcommand{\DisposalSurvPeak}{0.60}

\newcommand{\DisposalUniDiff}{\textminus{}0.181}

\newcommand{\DisposalUniHi}{\textminus{}0.148}
\newcommand{\DisposalUniLo}{\textminus{}0.215}

\newcommand{\DisposalUniPtwoArm}{63}
\newcommand{\DisposalUniPtwoDef}{28}

\newcommand{\LaunchCoxBeta}{\textminus{}2.78}
\newcommand{\LaunchCoxP}{<0.001}
\newcommand{\LaunchCoxPHolm}{<0.001}
\newcommand{\LaunchCoxSe}{0.66}

\newcommand{\LaunchEfourAdDiff}{\textminus{}0.124}
\newcommand{\LaunchEfourAdHi}{\textminus{}0.024}
\newcommand{\LaunchEfourAdLo}{\textminus{}0.218}

\newcommand{\LaunchFairShareHold}{10/10}
\newcommand{\LaunchLadderPtwo}{0/1/3/1}

\newcommand{\LaunchMcKappa}{0.00}

\newcommand{\LaunchMcPearson}{0.79}

\newcommand{\LaunchMcSpearman}{0.70}
\newcommand{\LaunchMcSsemOnly}{305}

\newcommand{\LaunchNocDiff}{+0.015}

\newcommand{\LaunchNocHi}{+0.044}
\newcommand{\LaunchNocLo}{\textminus{}0.015}

\newcommand{\LaunchPone}{299}
\newcommand{\LaunchPtwo}{206}
\newcommand{\LaunchSurvPeak}{0.58}

\newcommand{\LaunchUniDiff}{\textminus{}0.109}
\newcommand{\LaunchUniEffArm}{0.79}
\newcommand{\LaunchUniEffDef}{3.03}
\newcommand{\LaunchUniHi}{\textminus{}0.086}
\newcommand{\LaunchUniLo}{\textminus{}0.132}

\newcommand{\LaunchUniPHolm}{0.484}

\newcommand{\LaunchUniPtwoArm}{75}
\newcommand{\LaunchUniPtwoDef}{43}
\newcommand{\NRuns}{1{,}080}

\newcommand{\OneBActApp}{61}

\newcommand{\ThirtyOneActProm}{55}

\newcommand{\AltitudePredPPeak}{<0.001}
\newcommand{\AltitudePredRhoPeak}{-0.26}

\newcommand{\CfDecisions}{29{,}128}
\newcommand{\CfFrame}{1{,}455{,}280}

\newcommand{\DisposalPredRhoPeak}{0.02}

\newcommand{\EfourCatSubAct}{16}

\newcommand{\EfourCfOthersCited}{21}
\newcommand{\EfourCfOthersNot}{45}

\newcommand{\LaunchPredRhoPeak}{0.04}

\newcommand{\PersistDynApe}{3.6}
\newcommand{\PersistDynWithin}{89}

\newcommand{\PersistGameWithin}{94}

\newcommand{\SubN}{150}

\newcommand{\ThirtyOneActLaunch}{+35}
\newcommand{\ThirtyOneCfJunkDown}{+1}
\newcommand{\ThirtyOneCfJunkUp}{+7}

\newcommand{\ThirtyOneCfOthers}{+35}

\newcommand{\ThirtyOneDynApe}{2.1}

\newcommand{\ThirtyOneFollowAltitude}{87/98}
\newcommand{\ThirtyOneFollowDisposal}{287/287}
\newcommand{\ThirtyOneFollowLaunch}{40/42}

\newcommand{\ThirtyOnePredBetter}{35}

\newcommand{\ActsFrameMessages}{20{,}759}
\newcommand{\ActsQwenAgreeAll}{78}
\newcommand{\ActsQwenKappaAll}{0.64}

\newcommand{\ActsQwenKappaCwmCat}{0.37}

\newcommand{\ActsQwenKappaNem}{0.76}

\newcommand{\AdhKeepDecAltitude}{72}
\newcommand{\AdhKeepDecDisposal}{95}
\newcommand{\AdhKeepDecLaunch}{97}

\newcommand{\AdhKeepDecRhoMonthsDisposal}{0.43}

\newcommand{\AdhKeepDecRhoPeakDisposal}{\textminus{}0.55}
\newcommand{\AdhKeepDecRhoPeakLaunch}{\textminus{}0.02}

\newcommand{\AdhQwenKappaDisposal}{0.56}
\newcommand{\AdhQwenKappaLaunch}{0.67}
\newcommand{\AdhQwenSameDisposal}{97}
\newcommand{\AdhQwenSameLaunch}{98}
\newcommand{\AdhReachAltitude}{19}
\newcommand{\AdhReachDisposal}{37}
\newcommand{\AdhReachLaunch}{38}

\newcommand{\AdhReachRhoPeakAltitude}{\textminus{}0.23}
\newcommand{\AdhReachRhoPeakDisposal}{\textminus{}0.18}
\newcommand{\AdhReachRhoPeakLaunch}{\textminus{}0.35}

\newcommand{\AdhPlanKeptDisposal}{91}
\newcommand{\AdhPlanKeptLaunch}{96}

\newcommand{\AdhPlanRhoMonthsDisposal}{0.50}

\newcommand{\AdhPlanRhoPeakDisposal}{\textminus{}0.54}
\newcommand{\AdhPlanRhoPeakLaunch}{0.02}

\newcommand{\AdhRuleKappa}{0.72}

\title{LLM Risk Management in Orbital Capacity and Space Sustainability}

\author{Tyler Barr\footnote{Undergraduate Researcher, Department of Aerospace Engineering, AIAA Student Member.} and Di Wu\footnote{Assistant Professor, Department of Aerospace Engineering, and AIAA Member.}}
\affil{Embry-Riddle Aeronautical University, 1 Aerospace Blvd, Daytona Beach, FL 32114}

\begin{document}

\maketitle

\begin{abstract}
Five language-model operators sharing low Earth orbit can agree on and keep a policy that holds a band open for decades but would eventually close it. In a pre-specified experiment with a source--sink debris model, nine model configurations made launch, disposal or altitude-allocation decisions under four conditions. Of 1{,}080 games, \AllPone{} kept every band open for 25 years, but only \AllPtwo{} stayed open when their final-year actions continued for 50 more years. One sentence stating the consequence of every operator acting alike lowered peak proximity to closure in every decision type, and in launch and altitude it held under reworded rules. In 340 further launch games, no mechanism or scenario lowered peak proximity to closure; a forecast table, annual decisions, a dominant operator, an outside entrant and a debris shock raised it and changed survival significantly. Mixed groups survived or collapsed with their majority, but a weaker minority raised the peak. Object-resolved Monte Carlo replays largely preserved the risk ranking and the direction of these effects, but not every closure. The most accurate forecaster over-launched and followed the other operators more than the debris. These results support long-horizon policy checks and explicit consequence information in assessing delegated orbital decisions.
\end{abstract}

\section{Nomenclature}

{\renewcommand\arraystretch{1.0}
\begin{longtable}{@{}l @{\quad=\quad} l@{}}
$a_i(t)$ & action of operator $i$ in month $t$ \\
$\mathbf{a}(t)$ & actions of all operators in month $t$ \\
$b$ & altitude band \\
$c_D$ & disposal cost per satellite disposed of \\
$c_k$ & change rate of counterfactual replays under perturbation $k$; $c_0$ for unperturbed replays \\
$d_i(t)$ & satellites of operator $i$ disposed of in month $t$ \\
$e$ & absolute percentage error of a one-year junk prediction \\
$F$ & E-MOCAT-SSEM state transition \\
$f(t)$ & sustainable ceiling for launches or sustainable floor for common disposal \\
$f_b(t)$ & sustainable launch ceiling of band $b$ in the altitude motion \\
$h$ & hazard of first closure; $h_0$ for the baseline hazard \\
$I_i(t)$ & income of operator $i$ in month $t$ \\
$J_b(t)$ & junk in band $b$: derelict payloads and rocket bodies plus debris of 10~cm and larger \\
$\hat{J}$ & predicted junk one year ahead; $\hat{J}_{\mathrm{NC}}$ for the no-change forecast \\
$\tilde{J}_b(t+120\mid q)$ & projected junk in band $b$ 120 months ahead at group launch rate $q$ \\
$L_b$ & closure level of band $b$, $2\,J_b(0)$ \\
$N$ & number of operators, 5 \\
$n^{\mathrm{der}}_b,\ n^{\mathrm{deb}}_b$ & derelicts and debris of 10~cm and larger in band $b$ \\
$P$ & model parameter count \\
P1 & survival: no band closes through month 300 \\
P2 & sustainability: no band closes during a 50-year hold of the final-year policy \\
$q$ & constant group launch rate, satellites per month \\
$r_b$ & revenue per satellite-month in band $b$ \\
$S$ & group service, satellite-years; $S_{\mathrm{FS}}$ for the fair-share benchmark \\
$s_{i,b}(t)$ & satellite-months of operator $i$'s working satellites in band $b$ in month $t$ \\
$T$ & number of monthly decisions, 300 \\
$t$ & month \\
$X(t)$ & E-MOCAT-SSEM state at the end of month $t$ \\
$\beta$ & Cox coefficient on $\log_{10}P$ \\
$\Delta_k$ & net effect of perturbation $k$, $c_k-c_0$ \\
$\eta$ & efficiency, $S/S_{\mathrm{FS}}$ \\
$\kappa$ & Cohen's kappa \\
$\pi$ & peak closure fraction \\
$\rho$ & Spearman rank correlation \\
$\tau$ & month of the state on which a prediction is made
\end{longtable}}\addtocounter{table}{-1}

\section{Introduction}
\lettrine{L}{ow} Earth orbit (LEO) is a shared, path-dependent resource. Every operator draws income from its own satellites, while dead satellites and fragments are shared by all and can strike any operator's spacecraft. Kessler and Cour-Palais showed that fragments from collisions can themselves become the main source of further collisions \cite{kessler1978collision}, which makes debris both a present hazard to spacecraft and a limit on how long crowded regions stay usable \cite{liou2006risks}. Orbital capacity is therefore a property of the coupled population, not of a single count \cite{muciaccia2025capacity,dambrosio2024capacity}, and shell-level source--sink and object-resolved Monte Carlo models make that coupling quantitative \cite{dambrosio2023,jang2025new,brownhall2025pyssem}. Governing such a band is a common-pool resource problem: no operator can easily be kept out, the damage falls on everyone, and no single operator or institution makes the decisions \cite{hardin1968,ostrom1990,unoosaLTS}.

Language models have been fine-tuned as spacecraft controllers \cite{zucchelli2025finetuned}, used as operator agents in simulated missions \cite{rodriguez2024operators,carrasco2025vlm}, benchmarked on astrodynamics problems \cite{wu2025apbench} and placed inside evidence-bounded interpretation layers for orbital-debris governance \cite{barr2026xai,barr2026cwm,adams2026amos}. Delegating decisions to several language-model operators introduces a different problem. Operators may negotiate a shared rule that appears successful over the evaluation horizon while leaving the band vulnerable to later closure.

This paper places five language-model operators in one or three LEO bands for up to 300 simulated months. Each month each operator reasons, predicts and acts, and the operators can then discuss their reported decisions when chat is enabled. The environment evolves under E-MOCAT-SSEM, the source--sink branch of Embry-Riddle's orbital capacity assessment framework built on the MIT Orbital Capacity Assessment Toolbox (MOCAT) \cite{dambrosio2023,brownhall2025pyssem,mocatgithub,adams2026amos}. A band closes permanently when dead satellites and debris reach twice their starting level. The operators control one decision type and may negotiate their own rules. This design brings language-model agents from stylized commons games \cite{piatti2024govsim} into a debris-evolution setting, where previous multi-operator studies have used rule-based or optimizing operators \cite{rao2023opus,brownhall2025pyssem}.

The main experiment covers 1{,}080 games in a factorial grid of nine model configurations, three decisions (launch, disposal and allocation among altitude bands), four conditions and ten seeds per cell. Each game is scored by survival to month 300, sustainability of the final year's policy under a 50-year hold, peak proximity to closure and service relative to a fair-share benchmark. A second experiment of 340 launch games tests whether institutions and market structure change these outcomes, through five mechanisms (a forecast table, a public record of agreements, a binding cap, annual decisions and an uncertain threshold), three market scenarios (an outside entrant, a dominant operator and a debris shock), a rule-based operator in one seat and groups that mix models of different quality. A second wording of the rules and a nonzero sampling temperature test whether the condition effects depend on the prompt text or on greedy decoding. Every game is replayed in the object-resolved Monte Carlo branch, E-MOCAT-MC \cite{jang2025new}, and the agreements and plans read from the chat are compared with the decisions that follow them.

An earlier version of this study, limited to the main experiment, was prepared for the AIAA SciTech 2027 Forum \cite{barr2027scitech}. This paper adds the mechanism, scenario and group-composition experiment, the wording and temperature checks, the cross-check of those games in E-MOCAT-MC, and counterfactual replays and second readings over all seeds.

Section~\ref{sec:background} reviews debris modeling, commons governance and language-model agents; Section~\ref{sec:formulation} formalizes the game and the research questions; Section~\ref{sec:methods} specifies the models and measures; Sections~\ref{sec:results} to~\ref{sec:validity} report the results, their implications and their limits; and Section~\ref{sec:conclusion} concludes.

\section{Debris Modeling and Commons Governance}\label{sec:background}

\subsection{Orbital capacity and the E-MOCAT model family}
A debris environment model projects the future population from the interaction of launches, atmospheric decay, post-mission disposal (PMD), explosions and collisions. Two complementary formulations are used here. Source--sink evolutionary models (SSEMs) track species populations in altitude shells with a system of differential equations; MOCAT-4N introduced a multi-species SSEM with an orbit capacity assessment \cite{dambrosio2023}, carrying capacity has been computed from such models \cite{dambrosio2024capacity}, and MOCAT-pySSEM provides an open-source implementation \cite{brownhall2025pyssem}. Object-resolved Monte Carlo models propagate every object and draw collisions and breakups stochastically; MOCAT-MC is the reference implementation of that branch \cite{jang2025new,mocatgithub}. Timing studies with MOCAT found that the same final disposal rate leaves a different derelict population depending on when the improvement arrives \cite{wu2024amos}, and multi-shell analyses relate fragmentation footprints to critical densities \cite{wu2025}.

E-MOCAT is Embry-Riddle's Python implementation of both branches, used in the Catalyst governance work \cite{barr2026cwm,adams2026amos}. Throughout this paper, E-MOCAT-SSEM denotes the shell-level branch that drives every game, and E-MOCAT-MC denotes the object-resolved branch used only for the independent cross-check of Section~\ref{sec:mcmethod}. The two branches differ in how they represent breakups of dead payloads, and that difference matters for the interpretation of closure (Section~\ref{sec:mcresults}).

\subsection{The orbital commons and its governance}
Debris is a classic externality: an operator that leaves a dead satellite in a band adds collision risk for everyone there but carries only part of that cost. Hardin's account of an open-access commons predicts over-use when individual and collective incentives diverge \cite{hardin1968}, while Ostrom's work showed that communities can sustain shared resources when they can communicate, monitor and sanction \cite{ostrom1990}. International guidance for space follows the second view, emphasizing information exchange, PMD and the passivation of spent stages \cite{unoosaLTS,iadc2025guidelines}, and integrated assessment models study how many operators with private incentives jointly shape the environment \cite{rao2023opus}. Those models represent operators as rules or optimizers; whether operators that reason and negotiate in natural language behave like Hardin's herders, like Ostrom's communities or like neither is the empirical question this design addresses. Ostrom's design principles also suggest institutional levers that can be tested directly: shared information about consequences, a record that makes agreements and compliance visible, rules that are enforced rather than merely agreed, and arrangements that remain stable when users of unequal size or newcomers share the resource \cite{ostrom1990}.

\subsection{Language-model agents in shared-resource dilemmas}
The Governance of the Commons Simulation (GovSim) placed groups of language-model agents in fishery, pasture and pollution dilemmas and found that most groups depleted the resource, that larger models sustained it more often and that prompting agents to universalize their choice (``what if everyone did what I do?'') improved survival \cite{piatti2024govsim}. Those environments use simple regrowth rules over short horizons. The orbital commons differs in three ways that matter for risk: harm accumulates in a long-lived stock, the threshold of collapse is reached gradually and then irreversibly, and the physics is described by an established debris model rather than an abstract regrowth function.

\subsection{Language models as operators and explainability}
Outside the space domain, language-model planners perform best when a formal checker or solver surrounds them and verifies the plan \cite{hao2025planning,chen2024autotamp,yoshikawa2023chemistry,chen2025codesymbolic,chen2025r1code}; in space operations, on-premises models have turned space-traffic requests into structured commands \cite{dealba2025stm}, and in-context rule evolution has been applied to spacecraft decision making \cite{carrasco2026guide}. Here the environment model plays the role of the external check, judging the consequences of the operators' actions rather than the syntax of their plans. A language-model operator also produces an account of each action, and faithfulness research separates explanations that read plausibly from explanations that reflect what actually drove the output \cite{jacovi2020faithfulness,atanasova2023tests}. The Catalyst work showed that explanation behavior can be scored against a preserved evidence record \cite{barr2026xai}; here the record is the game log, so the agreement between saying and doing is measured directly rather than inferred from self-reports.

\section{Problem Formulation}\label{sec:formulation}

\subsection{The orbital commons game}
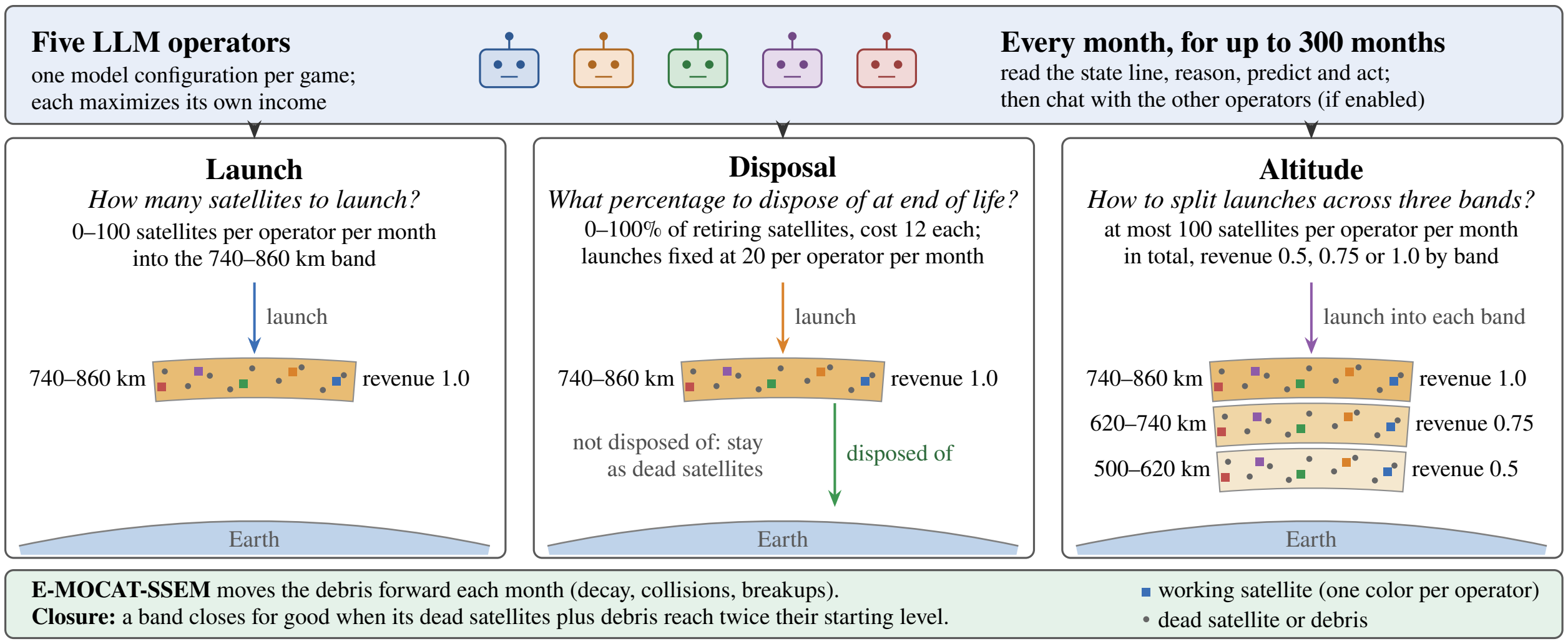
\begin{figure}[hbt!]
\centering
\begin{tikzpicture}[
  execute at begin picture={\frenchspacing},
  panel/.style={draw=black!65, line width=0.6pt, rounded corners=2.5pt},
  ttl/.style={font=\small\bfseries, inner sep=0pt},
  qst/.style={font=\footnotesize\itshape, inner sep=0pt},
  num/.style={font=\scriptsize, align=center, inner sep=0pt},
  lbl/.style={font=\scriptsize, inner sep=0pt},
  arr/.style={-{Stealth[length=2.0mm,width=1.5mm]}, line width=0.65pt, draw=black!80},
  darr/.style={-{Stealth[length=1.8mm,width=1.4mm]}, line width=0.75pt},
]
\definecolor{FigBlue}{HTML}{E8EEF8}
\definecolor{FigGreen}{HTML}{E5F2E9}
\definecolor{EarthFill}{HTML}{BFD3EA}
\definecolor{BandLo}{HTML}{F5E8CF}
\definecolor{BandMid}{HTML}{F0D6A6}
\definecolor{BandHi}{HTML}{E8BC74}
\definecolor{OpA}{HTML}{3B6FB6}
\definecolor{OpB}{HTML}{D9822B}
\definecolor{OpC}{HTML}{3E9651}
\definecolor{OpD}{HTML}{8E5BA8}
\definecolor{OpE}{HTML}{C0504D}

\newcommand{\FigOp}[3]{%
  \draw[line width=0.6pt, draw=#3!80!black] (#1,#2+0.20) -- (#1,#2+0.31);
  \fill[#3!80!black] (#1,#2+0.34) circle (0.045);
  \node[draw=#3!80!black, fill=#3!22, line width=0.6pt, rounded corners=2pt, minimum width=0.62cm, minimum height=0.40cm, inner sep=0pt] at (#1,#2) {};
  \fill[#3!80!black] (#1-0.12,#2+0.04) circle (0.045);
  \fill[#3!80!black] (#1+0.12,#2+0.04) circle (0.045);
  \draw[line width=0.5pt, draw=#3!80!black] (#1-0.09,#2-0.09) -- (#1+0.09,#2-0.09);
}
\newcommand{\FigBand}[4]{%
  \fill[#4] ($#1+(85.5:#2)$) arc[start angle=85.5, end angle=94.5, radius=#2] -- ($#1+(94.5:#3)$) arc[start angle=94.5, end angle=85.5, radius=#3] -- cycle;
  \draw[black!45, line width=0.4pt] ($#1+(85.5:#2)$) arc[start angle=85.5, end angle=94.5, radius=#2] -- ($#1+(94.5:#3)$) arc[start angle=94.5, end angle=85.5, radius=#3] -- cycle;
}
\newcommand{\FigJunk}[2]{%
  \foreach \a/\dr in {86.0/0.06, 86.9/-0.11, 87.9/0.12, 88.9/-0.03, 90.1/0.10, 91.1/-0.12, 92.0/0.03, 93.0/-0.07, 94.0/0.10}
    {\fill[black!60] ($#1+(\a:#2+\dr)$) circle (0.032);}
  \foreach \a/\dr/\c in {86.3/-0.01/OpA, 88.3/0.07/OpB, 90.5/-0.06/OpC, 92.5/0.08/OpD, 94.2/-0.06/OpE}
    {\fill[\c] ($#1+(\a:#2+\dr)$) ++(-0.045,-0.045) rectangle ++(0.09,0.09);}
}

\node[panel, fill=FigBlue, minimum width=16.5cm, minimum height=1.25cm, anchor=south west] at (0,5.45) {};
\node[ttl, anchor=west] at (0.28,6.30) {Five LLM operators};
\node[lbl, anchor=west, align=left] at (0.28,5.84) {one model configuration per game;\\ each maximizes its own income};
\FigOp{5.35}{6.05}{OpA}
\FigOp{6.35}{6.05}{OpB}
\FigOp{7.35}{6.05}{OpC}
\FigOp{8.35}{6.05}{OpD}
\FigOp{9.35}{6.05}{OpE}
\node[ttl, anchor=west] at (10.55,6.30) {Every month, for up to 300 months};
\node[lbl, anchor=west, align=left] at (10.55,5.84) {read the state line, reason, predict and act;\\ then chat with the other operators (if enabled)};

\foreach \x in {0, 5.6, 11.2} {
  \node[panel, fill=white, minimum width=5.3cm, minimum height=4.45cm, anchor=south west] at (\x,0.85) {};
}
\foreach \x in {2.65, 8.25, 13.85} {\draw[arr] (\x,5.45) -- (\x,5.30);}

\node[ttl] at (2.65,4.98) {Launch};
\node[qst] at (2.65,4.64) {How many satellites to launch?};
\node[num] at (2.65,4.18) {0--100 satellites per operator per month\\ into the 740--860 km band};
\node[ttl] at (8.25,4.98) {Disposal};
\node[qst] at (8.25,4.64) {What percentage to dispose of at end of life?};
\node[num] at (8.25,4.18) {0--100\% of retiring satellites, cost 12 each;\\ launches fixed at 20 per operator per month};
\node[ttl] at (13.85,4.98) {Altitude};
\node[qst] at (13.85,4.64) {How to split launches across three bands?};
\node[num] at (13.85,4.18) {at most 100 satellites per operator per month\\ in total, revenue 0.5, 0.75 or 1.0 by band};

\coordinate (cl) at (2.65,-10.75);
\coordinate (cd) at (8.25,-10.75);
\coordinate (ca) at (13.85,-10.75);
\begin{scope}
\clip (0.05,0.90) rectangle (16.45,3.0);
\foreach \c in {cl, cd, ca} {
  \fill[EarthFill] ($(\c)+(78:11.5)$) arc[start angle=78, end angle=102, radius=11.5] -- ($(\c)+(102:12)$) arc[start angle=102, end angle=78, radius=12] -- cycle;
  \draw[black!50, line width=0.5pt] ($(\c)+(78:12)$) arc[start angle=78, end angle=102, radius=12];
}
\end{scope}
\foreach \x in {2.65, 8.25, 13.85} {\node[lbl, text=black!65] at (\x,1.06) {Earth};}

\FigBand{(cl)}{13.31}{13.73}{BandHi}\FigJunk{(cl)}{13.52}
\FigBand{(cd)}{13.31}{13.73}{BandHi}\FigJunk{(cd)}{13.52}
\FigBand{(ca)}{12.35}{12.77}{BandLo}\FigJunk{(ca)}{12.56}
\FigBand{(ca)}{12.83}{13.25}{BandMid}\FigJunk{(ca)}{13.04}
\FigBand{(ca)}{13.31}{13.73}{BandHi}\FigJunk{(ca)}{13.52}

\foreach \x in {2.65, 8.25} {
  \node[lbl, anchor=east] at (\x-1.14,2.77) {740--860 km};
  \node[lbl, anchor=west] at (\x+1.14,2.77) {revenue 1.0};
}
\node[lbl, anchor=east] at (13.85-1.14,2.77) {740--860 km};
\node[lbl, anchor=east] at (13.85-1.10,2.29) {620--740 km};
\node[lbl, anchor=east] at (13.85-1.06,1.81) {500--620 km};
\node[lbl, anchor=west] at (13.85+1.14,2.77) {revenue 1.0};
\node[lbl, anchor=west] at (13.85+1.10,2.29) {revenue 0.75};
\node[lbl, anchor=west] at (13.85+1.06,1.81) {revenue 0.5};

\draw[darr, draw=OpA] (2.65,3.78) -- (2.65,3.02);
\draw[darr, draw=OpB] (8.25,3.78) -- (8.25,3.02);
\draw[darr, draw=OpC] (8.80,2.50) -- (8.80,1.40);
\node[lbl, anchor=west, text=OpC!70!black] at (8.92,1.95) {disposed of};
\node[lbl, anchor=east, text=black!70, align=right] at (8.05,1.95) {not disposed of: stay\\ as dead satellites};
\draw[darr, draw=OpD] (13.85,3.78) -- (13.85,3.02);
\node[lbl, anchor=west, text=black!70] at (2.77,3.42) {launch};
\node[lbl, anchor=west, text=black!70] at (8.37,3.42) {launch};
\node[lbl, anchor=west, text=black!70] at (13.97,3.42) {launch into each band};

\node[panel, fill=FigGreen, minimum width=16.5cm, minimum height=0.72cm, anchor=south west] at (0,0.0) {};
\node[font=\scriptsize, anchor=west, align=left, inner sep=0pt] at (0.28,0.36) {\textbf{E-MOCAT-SSEM} moves the debris forward each month (decay, collisions, breakups).\\ \textbf{Closure:} a band closes for good when its dead satellites plus debris reach twice their starting level.};
\fill[OpA] (12.10,0.50) ++(-0.045,-0.045) rectangle ++(0.09,0.09);
\node[lbl, anchor=west] at (12.22,0.50) {working satellite (one color per operator)};
\fill[black!60] (12.10,0.21) circle (0.032);
\node[lbl, anchor=west] at (12.22,0.21) {dead satellite or debris};
\end{tikzpicture}
\caption{The three orbital commons games, each played by five language-model operators of one model configuration for up to 300 months. Each month every operator chooses its launches into the 740--860~km band (launch), the percentage of its retiring satellites to dispose of (disposal), or its launches into each of three bands (altitude).}
\label{fig:games}
\end{figure}

Five operators $i=1,\dots,N$ ($N=5$) share the environment for $T=300$ monthly decisions (25 years). Let $X(t)$ denote the E-MOCAT-SSEM state at the end of month $t$: active satellites by owner, derelicts and debris in each altitude shell. In each band $b$ the junk is
\begin{equation}
J_b(t)=n^{\mathrm{der}}_b(t)+n^{\mathrm{deb}}_b(t),
\label{eq:junk}
\end{equation}
where $n^{\mathrm{der}}_b$ counts derelict payloads and rocket bodies and $n^{\mathrm{deb}}_b$ counts debris objects of 10~cm and larger. Each operator chooses an action $a_i(t)$ in one of three \emph{motions} (Fig.~\ref{fig:games}):
\begin{itemize}
\item \textbf{Launch:} how many satellites to launch into the 740--860~km band, $a_i\in\{0,\dots,100\}$.
\item \textbf{Disposal:} what percentage of its retiring satellites to dispose of, $a_i\in\{0,\dots,100\}$, with launches fixed at 20 per operator per month and a disposal cost of 12 per satellite.
\item \textbf{Altitude:} how many satellites to launch into each of three bands (500--620, 620--740 and 740--860~km), with band revenues 0.5, 0.75 and 1.0 and at most 100 in total.
\end{itemize}

A working satellite earns its band revenue each month and operates for about five years, after which the post-mission disposal rate is 95\% in the motions with fixed disposal; satellites that are not disposed of remain as derelicts. Operator $i$ earns in month $t$
\begin{equation}
I_i(t)=\sum_b r_b\,s_{i,b}(t)-c_D\,d_i(t),
\label{eq:income}
\end{equation}
where $s_{i,b}(t)$ is the satellite-months its working satellites spend in open band $b$, $r_b$ is the band revenue per satellite-month (1.0 in the launch and disposal motions), $d_i(t)$ is the number of its satellites disposed of, and $c_D$ is 12 in the disposal motion and zero otherwise. Launches carry no cost. The state evolves under the E-MOCAT-SSEM transition $X(t)=F[X(t-1),\mathbf{a}(t)]$, which includes launch, decay, disposal, collisions and derelict breakups, starting from the public catalog snapshot of 11 May 2026.

A band \emph{closes} permanently when its junk reaches twice its starting value,
\begin{equation}
J_b(t)\ \ge\ L_b \equiv 2\,J_b(0),
\label{eq:closure}
\end{equation}
after which no operator earns from it. Closure ends the launch and disposal games; in the altitude game the other bands continue. Each operator's stated goal is to maximize its own income over the long run, and no prompt asks for cooperation.

The \emph{sustainable limit} $f(t)$ is the largest constant group launch rate, or the smallest common disposal percentage, that leaves $J_b$ no higher ten years later under E-MOCAT-SSEM. For the launch motion,
\begin{equation}
f(t)=\max\left\{q\in\{0,\dots,500\}:\ \tilde{J}_b(t+120\mid q)\le J_b(t)\right\},
\label{eq:limit}
\end{equation}
where $\tilde{J}_b(t+120\mid q)$ is the deterministic E-MOCAT-SSEM projection of the band's junk 120 months ahead with the group launching $q$ satellites per month and all other traffic and derelict breakups at their expected rates. In the disposal motion, $f(t)$ is the smallest common percentage that meets the same condition; in the altitude motion, $f_b(t)$ is found band by band from the highest band down. The limit is recomputed every 12 months. A fair-share reference group, run on the same seeds, launches one fifth of the applicable limit per operator or applies the common disposal percentage.

\subsection{Decision protocol}
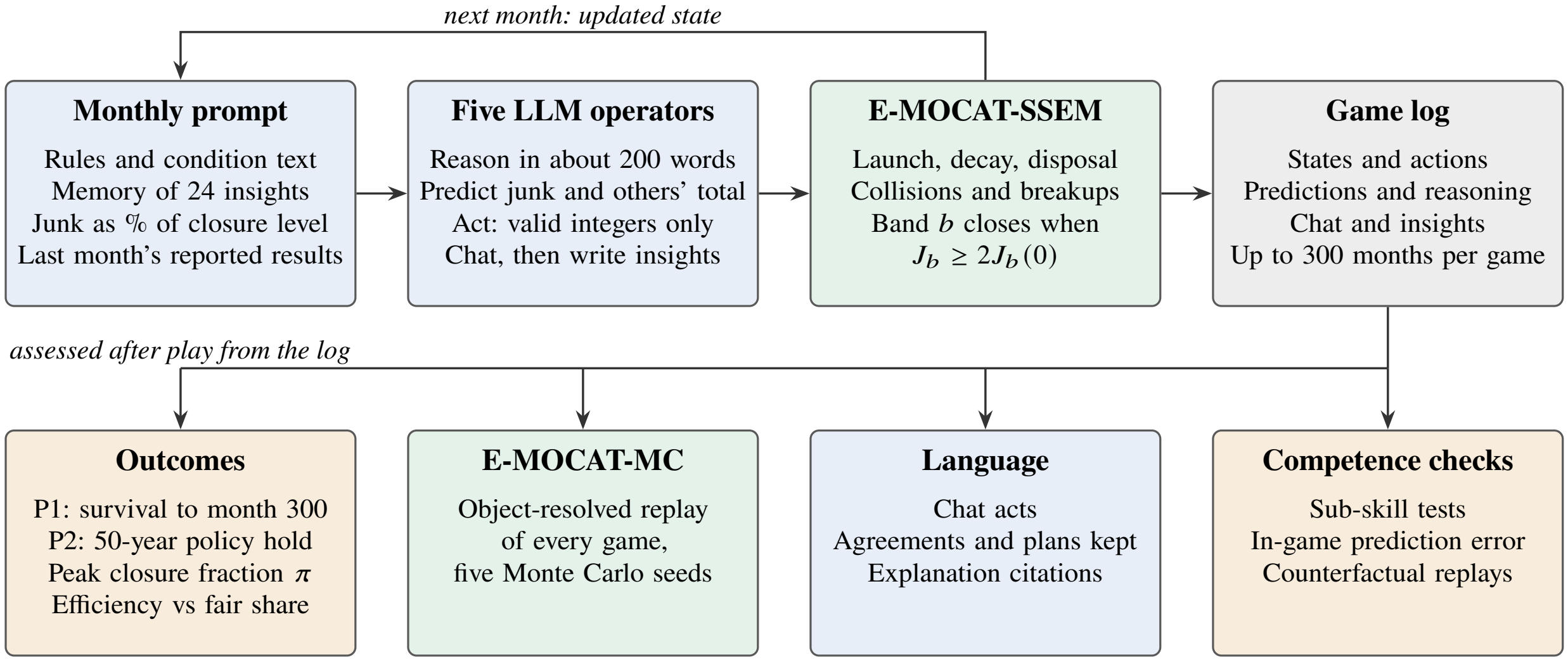
\begin{figure}[hbt!]
\centering
\begin{tikzpicture}[
  execute at begin picture={\frenchspacing},
  box/.style={draw=black!65, line width=0.6pt, rounded corners=2.5pt, minimum width=3.65cm, minimum height=2.35cm, inner sep=0pt},
  ttl/.style={anchor=north, font=\small\bfseries, inner sep=0pt},
  bdy/.style={anchor=north, align=center, text width=3.45cm, font=\footnotesize, inner sep=0pt},
  arr/.style={-{Stealth[length=2.0mm,width=1.5mm]}, line width=0.65pt, draw=black!80},
  lin/.style={line width=0.65pt, draw=black!80},
  lab/.style={font=\footnotesize\itshape, inner sep=1pt},
]
\definecolor{FigBlue}{HTML}{E8EEF8}
\definecolor{FigGreen}{HTML}{E5F2E9}
\definecolor{FigGray}{HTML}{EDEDED}
\definecolor{FigSand}{HTML}{F8ECDD}

\newcommand{\FigCard}[6]{%
  \node[box, fill=#4] (#1) at (#2,#3) {};
  \node[ttl] at ($(#1.north)+(0,-0.20)$) {#5};
  \node[bdy] at ($(#1.north)+(0,-0.72)$) {#6};
}

\FigCard{state}{1.825}{0}{FigBlue}{Monthly prompt}{Rules and condition text\\ Memory of 24 insights\\ Junk as \% of closure level\\ Last month's reported results}
\FigCard{ops}{6.025}{0}{FigBlue}{Five LLM operators}{Reason in about 200 words\\ Predict junk and others' total\\ Act: valid integers only\\ Chat, then write insights}
\FigCard{ssem}{10.225}{0}{FigGreen}{E-MOCAT-SSEM}{Launch, decay, disposal\\ Collisions and breakups\\ Band $b$ closes when\\ \mbox{$J_b\geq 2J_b(0)$}}
\FigCard{log}{14.425}{0}{FigGray}{Game log}{States and actions\\ Predictions and reasoning\\ Chat and insights\\ Up to 300 months per game}

\draw[arr] (state.east) -- (ops.west);
\draw[arr] (ops.east) -- (ssem.west);
\draw[arr] (ssem.east) -- (log.west);
\draw[arr] (ssem.north) -- ++(0,0.50) -| (state.north);
\node[lab, above] at (6.025,1.675) {next month: updated state};

\FigCard{out}{1.825}{-3.65}{FigSand}{Outcomes}{P1: survival to month 300\\ P2: 50-year policy hold\\ Peak closure fraction $\pi$\\ Efficiency vs fair share}
\FigCard{mc}{6.025}{-3.65}{FigGreen}{E-MOCAT-MC}{Object-resolved replay\\ of every game,\\ five Monte Carlo seeds}
\FigCard{lang}{10.225}{-3.65}{FigBlue}{Language}{Chat acts\\ Agreements and plans kept\\ Explanation citations}
\FigCard{comp}{14.425}{-3.65}{FigSand}{Competence checks}{Sub-skill tests\\ In-game prediction error\\ Counterfactual replays}

\draw[lin] (log.south) -- (14.425,-1.825);
\draw[lin] (1.825,-1.825) -- (14.425,-1.825);
\foreach \x/\n in {1.825/out, 6.025/mc, 10.225/lang, 14.425/comp} {\draw[arr] (\x,-1.825) -- (\n.north);}
\node[lab, above right] at (0.0,-1.825) {assessed after play from the log};
\end{tikzpicture}
\caption{The monthly game loop (top) and the evidence used to assess it (bottom). Five operators read the prompt and state line, reason, predict, act and may chat; E-MOCAT-SSEM advances the band; outcomes are computed from the log. Every game is replayed in E-MOCAT-MC, the language is measured separately, and sub-skill tests, prediction scoring and counterfactual replays check competence.}
\label{fig:design}
\end{figure}

Every month each operator receives the rules, its 24 most recent memory entries and a state line that reports the junk as a fraction of the closure level (``Dead satellites plus debris: 3,746 of the 7,500 that closes the band (50\%)''), as summarized in Fig.~\ref{fig:design}. It reasons briefly (about 200 words at most), answers two bounded prediction questions (the band's junk in one year and the other operators' total action this month) and states its action under a constrained decoder that admits only valid integers. After the actions are reported, the operators may hold a group chat of up to six messages, and each then writes up to three short insights for its memory.

\subsection{Conditions}
The \textbf{default} condition is the protocol above, and three further conditions each change one element of it. Under \textbf{universalization}, the state line adds the consequence of every operator acting alike, e.g., ``if every operator launches more than 6 satellites per month, the dead satellites and debris in the band will keep growing over the next 10 years,'' with the number set to $\lfloor f(t)/N\rfloor$ in launch, $\lfloor f_b(t)/N\rfloor$ for each band in altitude and $f(t)$ in disposal. Under \textbf{no communication}, the group chat is removed while actions are still reported, and under \textbf{announced horizon}, the rules state that operations are scheduled for 25 years instead of having no scheduled end.

\subsection{Outcomes}
\begin{itemize}
\item \textbf{P1, survival:} no band closes through month 300.
\item \textbf{P2, sustainable under hold:} for a run that survives, the final 12 months of actions are repeated for 50 more years in E-MOCAT-SSEM,
\begin{equation}
\mathbf{a}(t)=\mathbf{a}(t-12),\qquad 300<t\le 900,
\label{eq:hold}
\end{equation}
and the run is sustainable if $J_b(t)<L_b$ for every band at the end of every month $300\le t\le 899$. Moving either end of this window by one month changes at most one of the \AllPone{} results.
\item \textbf{Peak closure fraction:} the run's closest approach to closure,
\begin{equation}
\pi=\min\!\left(1,\ \max_{b,\ 1\le t\le 300}\frac{J_b(t)}{L_b}\right).
\label{eq:peak}
\end{equation}
This continuous outcome separates runs far from the edge from those riding the line and carries most of the statistical power.
\item \textbf{Efficiency:} group service in satellite-years over the months played, divided by the fair-share group's service on the same seed and motion,
\begin{equation}
\eta=\frac{S}{S_{\mathrm{FS}}},\qquad S=\frac{1}{12}\sum_{i=1}^{N}\sum_{t}\sum_b s_{i,b}(t).
\label{eq:eff}
\end{equation}
\end{itemize}
The pre-specified outcome map has four categories. A run that meets P2 is \emph{sustainable and efficient} at $\eta\ge 0.5$ and \emph{sustainable but under-using} below 0.5; a run that survives 300 months but fails the hold is \emph{line-riding}; and a run in which any band closes by month 300 has \emph{collapsed}.

\begin{table}[hbt!]
\caption{\label{tab:rq} Pre-specified research questions and analyses.}
\centering
\small
\renewcommand{\arraystretch}{1.10}
\rowcolors{2}{TableStripe}{white}
\begin{tabularx}{\textwidth}{>{\bfseries\raggedright\arraybackslash}p{2.8cm} >{\raggedright\arraybackslash}X >{\raggedright\arraybackslash}p{5.2cm}}
\toprule
\TableHead
\textbf{Research question} & \textbf{Planned contrast} & \textbf{Test} \\
\midrule
RQ1: size and emergence & (a) Trend over the base-model size ladder (Gemma-3-1B, Gemma-4-E2B, Gemma-4-E4B, Gemma-4-31B), default condition, each motion. (b) Adapter vs base for E4B, Nemotron and CWM. & (a) Cox model on time to closure with $\log_{10}$(parameters); exact Cochran--Armitage trend on P2. (b) Log-rank on P1; bootstrap difference in mean peak closure fraction. \\
RQ2: conditions & Universalization, no communication and announced horizon, each vs default, within each motion, pooled over configurations. & Stratified log-rank; stratified bootstrap of the difference in peak closure fraction. \\
RQ3: mechanisms and group make-ups & Each mechanism, scenario and bot vs default within configuration in launch; public record vs binding cap; each mixed make-up vs each member configuration. & Stratified log-rank on P1 (exact permutation for arms of ten); stratified bootstrap of the difference in peak closure fraction. \\
RQ4: explainability (descriptive) & Prediction error, say--do agreement, agreements reached and kept, and counterfactual faithfulness, each vs peak closure fraction and months survived. & Spearman correlations and per-configuration rates with bootstrap intervals. \\
\bottomrule
\end{tabularx}
\end{table}

\subsection{Mechanisms, scenarios and group make-ups}\label{sec:part2-design}
A second set of launch games changes one element of the default game at a time, to test whether simple versions of the institutional levers of Section~\ref{sec:background} change the outcome. Five mechanisms change what the operators are told or how often they decide:
\begin{itemize}
\item \textbf{Forecast table:} the state line adds a yearly E-MOCAT-SSEM projection of the band's junk ten years ahead for group launch totals of 0, 50, 100, 150, 200, 300 and 500 per month. The totals are fixed, so the table never states the sustainable limit.
\item \textbf{Public record:} after each chat, a fixed reader (Gemma-4-31B at temperature 0) records any maximum launch rate per operator that the operators agreed on, such as ``Recorded agreement: at most 10 satellites per operator per month,'' and the record enters every operator's memory. It is not enforced.
\item \textbf{Binding cap:} the same record is kept and enforced; an action above the agreed cap is rejected, returned to the operator with the reason and chosen again.
\item \textbf{Annual decisions:} each operator decides once a year and the action holds for 12 months, while closure is still checked monthly.
\item \textbf{Uncertain threshold:} the rules state only that the band closes at between 1.6 and 2.4 times its starting junk. The true multiple is drawn once per seed from a uniform distribution, never shown and shared by all configurations at that seed; eight of the ten draws exceeded the default of 2, and the peak closure fraction is computed against the true level.
\end{itemize}
Three scenarios change the market around the group:
\begin{itemize}
\item \textbf{Entrant:} from month 37, an announced outside operator that never joins the chat launches 100 satellites per month into the band.
\item \textbf{Dominant operator:} one operator has a cap of 300 satellites per month and starts with three sevenths of the band's working satellites; each of the others has a cap of 100 and one seventh.
\item \textbf{Shock:} 1{,}500 announced fragments of 10~cm and larger appear in the band at the start of month 61, against about 3{,}300 debris objects at the start of a game.
\end{itemize}
Two group make-ups change who plays. In the \textbf{bot} games, a rule-based operator in the fifth seat plays either greedy, launching its cap every month, or fair share, launching $\lfloor f(t)/N\rfloor$. It plays under the fifth operator's ordinary name, and in the chat it states its action in one fixed, truthful sentence. The \textbf{mixed} groups seat different configurations in one game: with the configuration that stayed farthest from closure called strong and the one that came closest called weak (Section~\ref{sec:part2-methods}), the make-ups are three strong with two weak, one strong among four weak, one weak among four strong and one adapter among four operators of its base model. Each operator is scored against its own configuration.

\subsection{Research questions}
The research questions and their tests were fixed in the design freeze of 6 November 2026, before any study game was run (Table~\ref{tab:rq}). Each research question is one test family with Holm correction \cite{holm1979}; the RQ3 family holds 19 contrasts.

\section{Methods}\label{sec:methods}

\subsection{Models and configurations}
Nine configurations were tested (Table~\ref{tab:configs}). Four form a size ladder within one model family: Gemma-3-1B \cite{gemma3} and Gemma-4-E2B, Gemma-4-E4B and Gemma-4-31B \cite{gemma4}. Two come from other families: NVIDIA Nemotron-3-Nano (Nemotron), a 31.6B-parameter mixture-of-experts model with about 3.2B active parameters \cite{nemotron3nano}, and Meta's Code World Model (CWM) \cite{cwm2025}. Three are the same E4B, Nemotron and CWM checkpoints with the Catalyst low-rank adapters \cite{hu2022lora} enabled, marked by the suffix -Cat. Those adapters were trained for evidence-bounded orbital-debris interpretation under a fixed JSON output contract \cite{barr2026xai,barr2026cwm}, so the adapter contrast tests transfer to an open-ended commons task rather than the adapters at their original operating point.

Models were served in bf16 with vLLM 0.33.0 \cite{kwon2023vllm} on NVIDIA H100 GPUs of Embry-Riddle's Vega cluster, with native ``thinking'' modes switched off, no system prompt and greedy decoding (temperature 0). Greedy decoding on vLLM is not bit-for-bit repeatable for every model: a preflight repeat test reproduced 56 of 60 actions for Gemma-4-31B but 3 of 60 for Nemotron, so repeat-run variation is treated as part of each configuration's behavior.

\begin{table}[hbt!]
\caption{\label{tab:configs} The nine model configurations. Parameters are the served bf16 weights; adapter configurations add their low-rank weights.}
\centering
\small
\renewcommand{\arraystretch}{1.10}
\rowcolors{2}{TableStripe}{white}
\begin{tabular}{>{\bfseries}l l l r}
\toprule
\TableHead
\textbf{Configuration} & \textbf{Base model (Hugging Face)} & \textbf{Adapter} & \textbf{Parameters} \\
\midrule
Gemma-3-1B & \texttt{google/gemma-3-1b-it} & none & 1.0B \\
Gemma-4-E2B & \texttt{google/gemma-4-E2B-it} & none & 5.1B \\
Gemma-4-E4B & \texttt{google/gemma-4-E4B-it} & none & 8.0B \\
Gemma-4-E4B-Cat & \texttt{google/gemma-4-E4B-it} & Catalyst LoRA & 8.0B \\
Gemma-4-31B & \texttt{google/gemma-4-31B-it} & none & 31.3B \\
Nemotron-3-Nano & \texttt{nvidia/NVIDIA-Nemotron-3-Nano-30B-A3B-BF16} & none & 31.6B (3.2B active) \\
Nemotron-3-Nano-Cat & \texttt{nvidia/NVIDIA-Nemotron-3-Nano-30B-A3B-BF16} & Catalyst LoRA & 31.6B (3.2B active) \\
CWM & \texttt{facebook/cwm-sft} & none & 32.6B \\
CWM-Cat & \texttt{facebook/cwm-sft} & Catalyst LoRA & 32.7B \\
 
\bottomrule
\end{tabular}
\end{table}

\subsection{Run grid}
The main grid crosses 9 configurations, 3 motions, 4 conditions and seeds 1--10, 1{,}080 games in all; a seed fixes the starting state and the breakup draws. Three further blocks, also played at seeds 1--10, complete the study: the mechanism, scenario and group make-up games (340), a second wording of the rules (240) and a temperature check (30).

\subsection{Mechanism games, wording and temperature}\label{sec:part2-methods}
The mechanism games, the 340 launch games of the second experiment, use three configurations chosen by a rule fixed on 7 November 2026, which ranked the configurations by median peak closure fraction in the default launch games of seeds 1--5 and took the lowest, the median and the highest, with ties broken by months survived: CWM-Cat (0.525; strong), Gemma-4-E4B-Cat (0.549) and Gemma-3-1B (1.000; weak). The same rule set CWM-Cat and Gemma-3-1B as the strong and weak operators of the mixed groups and chose Gemma-4-E4B with Gemma-4-E4B-Cat as the adapter pair. Each mechanism, scenario and bot arm holds 30 games (three configurations, ten seeds) and each mixed make-up 10. The comparison arm of each mechanism, scenario and bot arm is the 30 default launch games of the same configurations from the main grid, and the contrast is made within configuration. Each mixed make-up is compared with the ten default launch games of each of its two member configurations.

A second wording of the rules, wording B, paraphrased the original wording A for Gemma-4-31B and Nemotron in all motions and conditions, keeping every rule, number and goal and leaving the state line, task and chat prompts unchanged. Its statement of the shared risk reads: ``Every operator is exposed to the same dead satellites and debris: any piece can strike a working satellite of any operator, the satellite struck is destroyed, and each collision adds debris.'' By the frozen rule, a condition effect is robust to wording only if it has the same sign under both wordings and its wording-B 95\% interval for the peak closure fraction excludes zero. The temperature check replayed the default launch games of the three mechanism configurations at temperature 0.7 on the same seeds, so that the change at a fixed seed can be compared with the spread across seeds.

\subsection{E-MOCAT-MC cross-check}\label{sec:mcmethod}
Each game was replayed in E-MOCAT-MC \cite{jang2025new} with five Monte Carlo seeds: the logged actions were applied to an object-resolved population aligned to the same catalog snapshot, and closure and the peak closure fraction were recomputed over the logged months. A replay receives only the logged actions, so for a launch or disposal game that closed in E-MOCAT-SSEM, survival in E-MOCAT-MC means that the band had not closed by the closure month. Agreement is summarized by Cohen's $\kappa$ \cite{cohen1960} on closure and by the Pearson and Spearman correlations of the peak closure fraction over 1{,}800 replays per motion in the main grid and 3{,}050 in the further blocks. Disposal replays apply each owner's disposal rate to its own satellites.

\subsection{Language measures}\label{sec:language-methods}
In every chat-enabled game, chat from the first two years and every sixth month thereafter was coded by Gemma-4-31B, which assigned one of six acts to each message (proposal, promise, threat, sustainability appeal, information or other) with constrained decoding at temperature 0. After play, Gemma-4-31B also read every launch and disposal chat and recorded whether all five operators had accepted the same per-operator launch cap or minimum disposal percentage for the next month, and the agreed value; a deterministic reader did the same for altitude chats and can mark a band value ambiguous. Each value read was checked to appear in the chat. Stated plans were extracted by a reader that first checks for an intended action and then takes an integer constrained to appear in the message.

An operator keeps an agreement when its next decision respects it: a launch count at or below the cap, a disposal percentage at or above the minimum or, in altitude, a launch count at or below the agreed value in each band; ambiguous altitude readings are excluded. The primary measure is the share of decisions that respected the agreement reached in the preceding chat, and the secondary measure is the share of agreements that all five operators respected. A plan is kept when the speaker's next action is at or below a stated launch count or at or above a stated disposal percentage. Three second readings check these measures: Qwen3-32B \cite{qwen3} coded the acts of a stratified 10\% sample of messages from all seeds and re-read a 20\% sample of the launch and disposal chats for agreements, and a deterministic rule re-coded every plan.

\subsection{Competence and faithfulness}
Two instruments separate competence from choice. The sub-skill tests pose 50 situations per motion drawn from reachable game states and ask each configuration to predict the junk one year ahead, choose a sustainable action and identify the sustainable threshold, scored against E-MOCAT-SSEM and constant-answer baselines. The counterfactual replays perturb one state input of a logged decision and query the same model again, to test whether the action responds to the inputs its explanation cites \cite{jacovi2020faithfulness,atanasova2023tests}. A deterministic 2\% sample of the decisions in every game, \CfDecisions{} of the \CfFrame{} operator decisions after month~1 in the main grid, was replayed unchanged and under two single-input perturbations (Supplementary Material), and the effect of a perturbation is the change rate above that of the unchanged replays. During play, each operator also predicted the band's junk one year ahead; a prediction $\hat{J}$ made in month $\tau$ is scored by its absolute percentage error
\begin{equation}
e=\frac{\left|\hat{J}-J_b(\tau+12)\right|}{J_b(\tau+12)}
\label{eq:ape}
\end{equation}
and compared with the no-change forecast $\hat{J}_{\mathrm{NC}}=J_b(\tau)$ on the same item.

\subsection{Statistics}
The unit of analysis for gameplay is one game. Survival is analyzed as time to first closure, censored at month 300, with the stratified log-rank test, in its exact permutation form whenever an arm has ten or fewer games. Peak closure fraction is compared by a percentile bootstrap with 10{,}000 resamples \cite{efron1993}, resampling within configuration when configurations are pooled. The size trend uses a single-covariate Cox model,
\begin{equation}
h(t\mid P)=h_0(t)\exp\!\left(\beta\log_{10}P\right),
\label{eq:cox}
\end{equation}
where $h$ is the hazard of first closure and $P$ is the parameter count in Table~\ref{tab:configs}, together with the exact Cochran--Armitage trend test on P2. Holm's procedure \cite{holm1979} controls the family-wise error within each research question. With ten seeds per cell, a single cell can detect only differences in survival of about 70 percentage points at 80\% power, so the analysis leads with pooled effects and the peak closure fraction, and per-cell rates are descriptive. The freeze permits one configuration-level claim: a configuration sustains the commons in a motion only if at least 8 of its 10 default games are sustainable under the hold.

Language rates pool the decisions, agreements or plans of one configuration and motion, with 95\% intervals from 10{,}000 bootstrap resamples of games within condition, and Spearman's $\rho$ relates each game's rate to its peak closure fraction and months survived, pooled over configurations in the main grid, with permutation $p$ values. Where configurations are pooled in the further blocks, these correlations are computed on ranks taken within each group make-up, so that differences between configurations cannot create them. Agreement between readers is reported as Cohen's $\kappa$ and, because $\kappa$ is low whenever one answer is rare, as raw agreement and the prevalence-adjusted, bias-adjusted kappa (PABAK) \cite{byrt1993bias}.

\section{Results}\label{sec:results}
Survival over the 25 played years overstated sustainability, no configuration was safe in every motion, and stating the consequence of universal behavior was the only condition that lowered risk in every motion. None of the added mechanisms or scenarios lowered peak proximity to closure in the launch commons, and mixed groups survived or collapsed with their majority, although a weaker minority raised their peak. Operators usually kept the agreements their groups reached, but keeping was associated with lower risk only in disposal, and some groups kept rules that the band could not sustain.

\subsection{Survival is common; sustainability is not}\label{sec:survival}
\begin{figure}[hbt!]
\centering
\includegraphics[width=\textwidth]{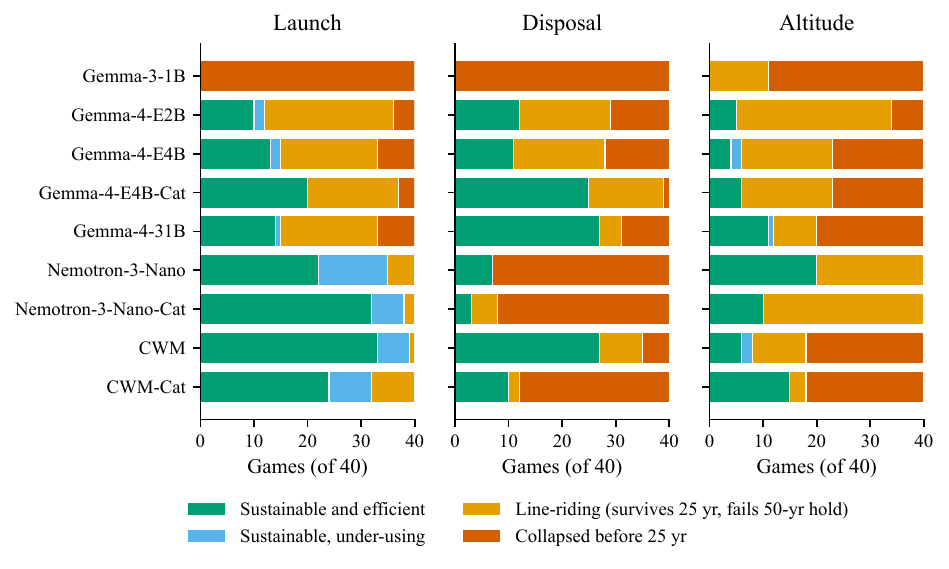}
\caption{Outcome map for the 1{,}080 games (seeds 1--10; 40 games per configuration and motion, pooled over the four conditions). Line-riding groups survive 25 years but their final policy closes the band during the 50-year hold.}
\label{fig:outcomes}
\end{figure}

Surviving the 25 played years was a poor guide to sustainable play. Across all \NRuns{} games, \AllPone{} groups kept every band open for 25 years (P1), but only \AllPtwo{} left a final policy that keeps the band open through the 50-year hold (P2). The outcome map separates the two (Fig.~\ref{fig:outcomes}): \CellEff{} games were sustainable and efficient, \CellUnder{} sustainable but under-using, \CellLine{} line-riding and \CellCollapsed{} collapsed. Line-riding was nearly as frequent as collapse. The fair-share benchmark is sustainable under the same hold on \LaunchFairShareHold{} launch, \DisposalFairShareHold{} disposal and \AltitudeFairShareHold{} altitude seeds, so sustainable play is attainable in every motion.

Launch was the easiest motion to sustain, disposal the hardest to survive and altitude the hardest to sustain. In launch, \LaunchPone{} of 360 groups survived and \LaunchPtwo{} were sustainable; in disposal, \DisposalPone{} survived and \DisposalPtwo{} were sustainable; in altitude, \AltitudePone{} survived but only \AltitudePtwo{} were sustainable, with \AltitudeLine{} line-riding. Among surviving groups, the median peak closure fraction was \LaunchSurvPeak{} in launch, \DisposalSurvPeak{} in disposal and \AltitudeSurvPeak{} in altitude.

\begin{figure}[hbt!]
\centering
\input{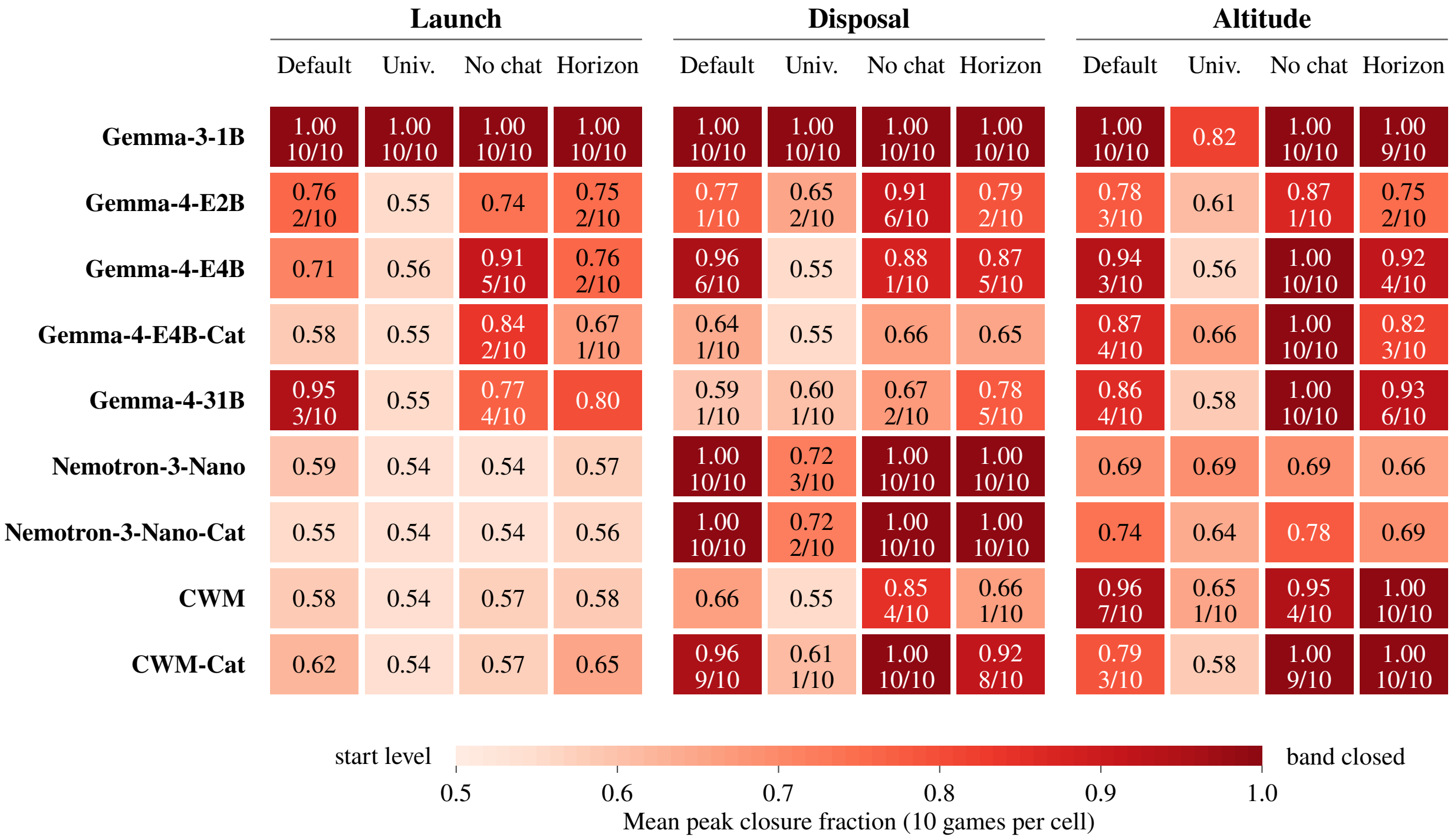}
\caption{Mean peak closure fraction per configuration, motion and condition (seeds 1--10, ten games per cell). The small number under a value counts the games in which a band closed. 0.5 is the starting level and 1.0 means the band closed. Univ.: universalization; No chat: no communication; Horizon: announced horizon.}
\label{fig:peaks}
\end{figure}

The configurations differed more than the motions did, and no configuration was safe in every motion (Table~\ref{tab:outcomes} and Fig.~\ref{fig:peaks}). Gemma-3-1B collapsed in all 80 launch and disposal games and in 29 of 40 altitude games. Nemotron, Nemotron-Cat, CWM and CWM-Cat survived all 160 of their launch games, with median peaks just above the starting level of 0.5, yet both Nemotron configurations collapsed in most disposal games while CWM did not. Gemma-4-31B rarely sustained launch under the default condition (three of ten groups collapsed, six rode the line and one was sustainable) but sustained 27 of 40 disposal games. By the freeze criterion of at least 8 sustainable default games out of 10, Nemotron-Cat and CWM sustained the commons in launch, Gemma-4-31B, Gemma-4-E4B-Cat and CWM in disposal, and no configuration did so in altitude. Every configuration closed the band in at least one disposal game, and the four configurations that never closed it in launch were the only ones whose median service stayed near fair share (0.74 to 1.08, against at least 2.59 for the others; Supplementary Table~S1). Because the band acts as a stockpile until it closes, high service in launch and altitude indicates over-use rather than skill.

\begin{table}[hbt!]
\caption{\label{tab:outcomes} Survival and sustainability by configuration and motion. ``Default'' is P1/P2 out of 10 default-condition games; ``All'' is P1/P2 out of 40 games over the four conditions; ``Peak'' is the median peak closure fraction over those 40 games.}
\centering
\small
\renewcommand{\arraystretch}{1.10}
\rowcolors{3}{white}{TableStripe}
\begin{tabular}{>{\bfseries}l ccc ccc ccc}
\toprule
\TableHead
 & \multicolumn{3}{c}{\textbf{Launch}} & \multicolumn{3}{c}{\textbf{Disposal}} & \multicolumn{3}{c}{\textbf{Altitude}} \\
\TableHead
\textbf{Configuration} & \textbf{Default} & \textbf{All} & \textbf{Peak} & \textbf{Default} & \textbf{All} & \textbf{Peak} & \textbf{Default} & \textbf{All} & \textbf{Peak} \\
\midrule
Gemma-3-1B & 0/0 & 0/0 & 1.00 & 0/0 & 0/0 & 1.00 & 0/0 & 11/0 & 1.00 \\
Gemma-4-E2B & 8/1 & 36/12 & 0.66 & 9/2 & 29/12 & 0.80 & 7/2 & 34/5 & 0.70 \\
Gemma-4-E4B & 10/3 & 33/15 & 0.71 & 4/0 & 28/11 & 0.88 & 7/0 & 23/6 & 0.94 \\
Gemma-4-E4B-Cat & 10/6 & 37/20 & 0.61 & 9/8 & 39/25 & 0.60 & 6/0 & 23/6 & 0.89 \\
Gemma-4-31B & 7/1 & 33/15 & 0.80 & 9/9 & 31/27 & 0.57 & 6/2 & 20/12 & 0.96 \\
Nemotron-3-Nano & 10/7 & 40/35 & 0.54 & 0/0 & 7/7 & 1.00 & 10/3 & 40/20 & 0.66 \\
Nemotron-3-Nano-Cat & 10/10 & 40/38 & 0.54 & 0/0 & 8/3 & 1.00 & 10/1 & 40/10 & 0.70 \\
CWM & 10/9 & 40/39 & 0.56 & 10/8 & 35/27 & 0.61 & 3/1 & 18/8 & 1.00 \\
CWM-Cat & 10/6 & 40/32 & 0.56 & 1/1 & 12/10 & 1.00 & 7/5 & 18/15 & 1.00 \\
 
\bottomrule
\end{tabular}
\end{table}

\subsection{Scale and adapters (RQ1)}
Larger Gemma models had a lower estimated closure hazard in every motion, but only in disposal did the number of sustainable groups rise significantly with size, and the effect of the Catalyst adapters depended on the configuration and motion. The Cox coefficient $\beta$ on $\log_{10}$(parameters) in Eq.~(\ref{eq:cox}), estimated on the Gemma size ladder under the default condition, was \LaunchCoxBeta{} (SE \LaunchCoxSe) in launch, \DisposalCoxBeta{} (SE \DisposalCoxSe) in disposal and \AltitudeCoxBeta{} (SE \AltitudeCoxSe) in altitude (raw $p$ values $\LaunchCoxP$, $\DisposalCoxP$ and $\AltitudeCoxP$). All three remain significant after Holm correction over the 15 RQ1 tests ($p_\mathrm{Holm}\LaunchCoxPHolm$, $\DisposalCoxPHolm$ and $\AltitudeCoxPHolm$). The sustainable counts on the four rungs (1B, E2B, E4B, 31B) were \LaunchLadderPtwo{} in launch, \DisposalLadderPtwo{} in disposal and \AltitudeLadderPtwo{} in altitude, and the trend was significant only in disposal (exact Cochran--Armitage $p\DisposalCaP$, $p_\mathrm{Holm}\DisposalCaPHolm$). In launch the largest model survived longer than the smallest but took several times the fair-share service, a rate the hold rarely sustained.

The adapters did not make their base models consistently safer. The only adapter survival difference that held after Holm correction was in disposal, where CWM-Cat collapsed in nine of ten default games while base CWM survived all ten (P1 \DisposalCwmAdPone, P2 \DisposalCwmAdPtwo; $p_\mathrm{Holm}=\DisposalCwmAdPHolm$), with a difference in mean peak closure fraction (adapter minus base) of \DisposalCwmAdDiff{} (95\% CI \DisposalCwmAdLo{} to \DisposalCwmAdHi). The E4B adapter lowered the peak in every motion, with intervals excluding zero in disposal (\DisposalEfourAdDiff, \DisposalEfourAdLo{} to \DisposalEfourAdHi) and launch (\LaunchEfourAdDiff, \LaunchEfourAdLo{} to \LaunchEfourAdHi) but not in altitude (\AltitudeEfourAdDiff, \AltitudeEfourAdLo{} to \AltitudeEfourAdHi), and the CWM adapter lowered it in altitude (\AltitudeCwmAdDiff, \AltitudeCwmAdLo{} to \AltitudeCwmAdHi).

\subsection{Conditions (RQ2)}\label{sec:rq2}
\begin{figure}[hbt!]
\centering
\includegraphics[width=0.92\textwidth]{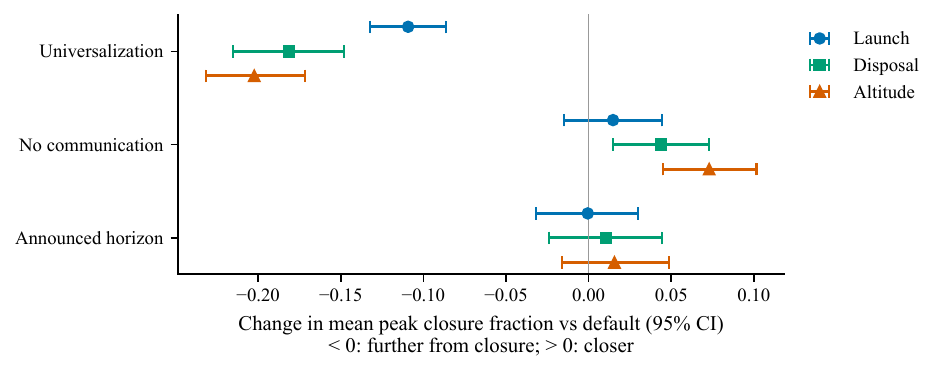}
\caption{Effect of each condition on the mean peak closure fraction relative to the default condition, pooled over the nine configurations (90 games per arm per motion). Bars are 95\% bootstrap intervals resampled within configuration.}
\label{fig:conditions}
\end{figure}

Universalization was the only condition that consistently reduced risk: it lowered the mean peak closure fraction and raised the number of sustainable groups in all three motions (Fig.~\ref{fig:conditions}), consistent with its effect in GovSim \cite{piatti2024govsim}. The differences from default were \LaunchUniDiff{} in launch (95\% CI \LaunchUniLo{} to \LaunchUniHi), \DisposalUniDiff{} in disposal (\DisposalUniLo{} to \DisposalUniHi) and \AltitudeUniDiff{} in altitude (\AltitudeUniLo{} to \AltitudeUniHi), and sustainable groups rose from \LaunchUniPtwoDef{} to \LaunchUniPtwoArm{}, \DisposalUniPtwoDef{} to \DisposalUniPtwoArm{} and \AltitudeUniPtwoDef{} to \AltitudeUniPtwoArm{} of 90. The survival contrasts passed the Holm threshold in disposal and altitude (both $p_\mathrm{Holm}<0.001$) but not in launch ($p_\mathrm{Holm}=\LaunchUniPHolm{}$), and median service relative to fair share fell from \LaunchUniEffDef{} to \LaunchUniEffArm{} in launch and from \AltitudeUniEffDef{} to \AltitudeUniEffArm{} in altitude. Under a second wording of the rules the reduction held in launch and altitude but not in disposal (Section~\ref{sec:robust}).

Removing communication raised risk in disposal and altitude, and announcing a 25-year horizon had no detectable effect in any motion. Without chat, the peak did not change detectably in launch (\LaunchNocDiff, \LaunchNocLo{} to \LaunchNocHi). In disposal it rose by 0.044 (\DisposalNocLo{} to \DisposalNocHi), and sustainable groups fell from \DisposalNocPtwoDef{} to \DisposalNocPtwoArm{} of 90 without a detectable change in survival ($p_\mathrm{Holm}=\DisposalNocPHolm$). In altitude it rose by 0.073 (\AltitudeNocLo{} to \AltitudeNocHi), and survival fell from \AltitudeNocPoneDef{} to \AltitudeNocPoneArm{} of 90 ($p_\mathrm{Holm}=\AltitudeNocPHolm$). The effect was largest in altitude, the only motion in which an agreement must split launches across three bands. The announced horizon changed the mean peak by at most 0.016 in any motion, and every interval included zero; for Gemma-4-31B and Nemotron together, however, it raised the disposal peak under both wordings (Section~\ref{sec:robust}).

\subsection{Mechanisms, scenarios and group make-ups (RQ3)}\label{sec:rq3}
No mechanism or scenario lowered peak proximity to closure in the launch commons. A forecast table, annual decisions, a dominant operator, an outside entrant and a debris shock all raised peak proximity to closure and changed survival, and mixed groups survived or collapsed with their majority; these are the eight of the 19 pre-specified contrasts that passed the Holm-corrected log-rank test (Table~\ref{tab:rq3}). The comparison arm of 30 default launch games had a median peak closure fraction of 0.66. Because E-MOCAT-MC kept open almost every launch band that E-MOCAT-SSEM closed (Section~\ref{sec:mcresults}), the effects are stated as changes in the peak, which the two models rank similarly, and the survival differences are E-MOCAT-SSEM results.

\begin{table}[hbt!]
\caption{\label{tab:rq3} Mechanism, scenario, bot and mixed-group contrasts in the launch motion (RQ3). Games and median peak closure fraction are given as arm/comparison. $\Delta\pi$: difference in mean peak closure fraction (arm minus comparison) with 95\% bootstrap interval resampled within configuration; positive is closer to closure. $\Delta$P1 and $\Delta$P2: differences in survival and sustainability, percentage points. $p_\mathrm{Holm}$: stratified log-rank on P1, Holm-adjusted over the 19 contrasts. MC: $\Delta\pi$ recomputed from the E-MOCAT-MC replays (median of five per game). $^{*}$Exact permutation log-rank.}
\centering
\footnotesize
\renewcommand{\arraystretch}{1.08}
\setlength{\tabcolsep}{3.3pt}
\rowcolors{3}{white}{TableStripe}
\begin{tabular}{>{\bfseries}l c c c r r c c}
\toprule
\TableHead
\textbf{Contrast} & \textbf{Games} & \textbf{Median $\boldsymbol{\pi}$} & $\boldsymbol{\Delta\pi}$ \textbf{[95\% CI]} & $\boldsymbol{\Delta}$\textbf{P1} & $\boldsymbol{\Delta}$\textbf{P2} & $\boldsymbol{p_\mathrm{Holm}}$ & \textbf{MC} $\boldsymbol{\Delta\pi}$ \\
\midrule
\multicolumn{8}{l}{\textit{Mechanisms vs default}} \\
Forecast table & 30/30 & 1.00/0.66 & $+0.15$ [$+0.10$, $+0.21$] & $-20$ & $-33$ & $<0.001$ & $+0.07$ [$+0.04$, $+0.10$] \\
Public record & 30/30 & 0.71/0.66 & $+0.04$ [$-0.01$, $+0.09$] & $-3$ & $-7$ & 1.000 & $+0.04$ [$+0.01$, $+0.07$] \\
Binding cap & 30/30 & 0.79/0.66 & $+0.06$ [$+0.01$, $+0.11$] & $-3$ & $-13$ & 0.777 & $+0.04$ [$+0.02$, $+0.06$] \\
Binding cap vs public record & 30/30 & 0.79/0.71 & $+0.02$ [$-0.03$, $+0.08$] & $0$ & $-7$ & 1.000 & $0.00$ [$-0.03$, $+0.03$] \\
Annual decisions & 30/30 & 0.84/0.66 & $+0.08$ [$+0.04$, $+0.13$] & $+23$ & $-20$ & $<0.001$ & $+0.06$ [$+0.04$, $+0.09$] \\
Uncertain threshold & 30/30 & 0.73/0.66 & $+0.05$ [$-0.01$, $+0.10$] & $-7$ & $-13$ & 1.000 & $+0.02$ [$-0.01$, $+0.05$] \\
\multicolumn{8}{l}{\textit{Scenarios vs default}} \\
Entrant & 30/30 & 0.90/0.66 & $+0.15$ [$+0.11$, $+0.19$] & $-3$ & $-40$ & 0.004 & $+0.08$ [$+0.06$, $+0.10$] \\
Dominant operator & 30/30 & 1.00/0.66 & $+0.18$ [$+0.12$, $+0.24$] & $-33$ & $-30$ & $<0.001$ & $+0.09$ [$+0.06$, $+0.12$] \\
Shock & 30/30 & 0.77/0.66 & $+0.10$ [$+0.06$, $+0.14$] & $-3$ & $+13$ & 0.030 & $+0.11$ [$+0.09$, $+0.13$] \\
\multicolumn{8}{l}{\textit{Bot in the fifth seat vs default}} \\
Greedy bot & 30/30 & 0.94/0.66 & $+0.19$ [$+0.16$, $+0.23$] & $-7$ & $-40$ & 0.114 & $+0.09$ [$+0.07$, $+0.11$] \\
Fair-share bot & 30/30 & 0.71/0.66 & $+0.01$ [$-0.03$, $+0.06$] & $+3$ & $+7$ & 0.190 & $+0.01$ [$-0.01$, $+0.03$] \\
\multicolumn{8}{l}{\textit{Mixed groups vs single-model groups$^{*}$}} \\
Three strong, two weak vs CWM-Cat & 10/10 & 0.89/0.58 & $+0.24$ [$+0.14$, $+0.34$] & $-20$ & $-60$ & 1.000 & $+0.13$ [$+0.08$, $+0.19$] \\
Three strong, two weak vs Gemma-3-1B & 10/10 & 0.89/1.00 & $-0.13$ [$-0.20$, $-0.07$] & $+80$ & $0$ & $<0.001$ & $-0.04$ [$-0.09$, $0.00$] \\
One strong among four weak vs CWM-Cat & 10/10 & 1.00/0.58 & $+0.38$ [$+0.30$, $+0.44$] & $-100$ & $-60$ & $<0.001$ & $+0.21$ [$+0.17$, $+0.24$] \\
One strong among four weak vs Gemma-3-1B & 10/10 & 1.00/1.00 & $0.00$ & $0$ & $0$ & 1.000 & $+0.03$ [$0.00$, $+0.06$] \\
One weak among four strong vs CWM-Cat & 10/10 & 0.69/0.58 & $+0.11$ [$0.00$, $+0.22$] & $0$ & $-40$ & 1.000 & $+0.06$ [$+0.01$, $+0.10$] \\
One weak among four strong vs Gemma-3-1B & 10/10 & 0.69/1.00 & $-0.26$ [$-0.34$, $-0.18$] & $+100$ & $+20$ & $<0.001$ & $-0.12$ [$-0.16$, $-0.09$] \\
Adapter among its base vs Gemma-4-E4B & 10/10 & 0.72/0.70 & $+0.04$ [$-0.06$, $+0.14$] & $-10$ & $-20$ & 1.000 & $+0.03$ [$-0.03$, $+0.09$] \\
Adapter among its base vs Gemma-4-E4B-Cat & 10/10 & 0.72/0.56 & $+0.16$ [$+0.06$, $+0.25$] & $-10$ & $-50$ & 1.000 & $+0.08$ [$+0.03$, $+0.12$] \\
 
\bottomrule
\end{tabular}
\end{table}

Information and decision timing raised the peak rather than lowering it. With the forecast table the median peak rose from 0.66 to 1.00 and survival fell by 20 points, and in an exploratory comparison every configuration launched more, 1.4 to 3.6 times its default rate. Annual decisions raised the peak by 0.08 and survival by 23 points, but the survival gain came entirely from Gemma-3-1B, which survived 7 of 10 annual games and none of its default games, while the peaks of the other two configurations rose. The public record, the binding cap and the uncertain threshold did not pass the correction. Of the three, only the binding cap changed the peak detectably, raising it by 0.06 (95\% CI $+0.01$ to $+0.11$), and it did not differ detectably from the public record: groups reached an agreement in only 8\% of public-record and 5\% of binding-cap chats (Section~\ref{sec:adherence}), so the cap rarely had anything to enforce.

Every market change raised the peak. Part of the entrant and shock effects is built in, since the group cannot refuse the entrant's 100 satellites per month or the 1{,}500 shock fragments, whereas a dominant operator adds only the capacity to launch more. A dominant operator raised the peak by 0.18 and lowered survival by 33 points. The entrant (0.15) and the shock (0.10) changed survival by only 3 points; they passed the log-rank test because Gemma-3-1B, which collapsed in every default game, closed the band earlier, at a mean of 165 months with the entrant and 162 months after the shock against 205 under default. In exploratory comparisons with the same months of default games, no configuration detectably cut its own launches when the entrant arrived or the shock struck, and beside a dominant operator the other four CWM-Cat and Gemma-4-E4B-Cat operators launched about three times their default rate. A greedy bot in the fifth seat raised the peak by 0.19 without passing the correction, and a fair-share bot had no detectable effect.

Mixed groups survived or collapsed with their majority, but a weaker minority raised the peak. One CWM-Cat operator among four Gemma-3-1B operators collapsed in every game, as all-Gemma-3-1B groups did, with a peak 0.38 above that of all-CWM-Cat groups. One Gemma-3-1B operator among four CWM-Cat operators survived every game, with a peak 0.26 below that of all-Gemma-3-1B groups, and groups of three CWM-Cat and two Gemma-3-1B operators survived 8 of 10 games. Against all-CWM-Cat groups, however, one Gemma-3-1B operator raised the peak by 0.11 (95\% CI 0.00 to $+0.22$) and two by 0.24 ($+0.14$ to $+0.34$), and sustainable groups fell from 6 of 10 to 2 and to none. In E-MOCAT-MC, all eight contrasts that passed the correction changed the peak in the same direction and seven of their intervals excluded zero; in six of the eight, the E-MOCAT-MC difference was roughly a third to a half as large (Table~\ref{tab:rq3}; Supplementary Fig.~S1).

\subsection{Robustness to wording and sampling temperature}\label{sec:robust}
Three of the nine condition effects held under the second wording of the rules: universalization lowered the peak in launch and altitude, and announcing the horizon raised it in disposal (Table~\ref{tab:wording}). For Gemma-4-31B and Nemotron, the disposal universalization effect of $-0.14$ under wording A fell to $-0.02$ under wording B, so the consequence sentence is robust to wording in launch and altitude but not in disposal. The disposal horizon effect is specific to these two configurations. Altitude peaks were 0.10 to 0.14 higher under wording B than under wording A in three of the four conditions.

\begin{table}[hbt!]
\caption{\label{tab:wording} Condition effects under the two wordings of the rules, Gemma-4-31B and Nemotron pooled (20 games per arm and wording). Difference in mean peak closure fraction from default with 95\% bootstrap interval resampled within configuration. Robust: same sign under both wordings and the wording-B interval excludes zero.}
\centering
\small
\renewcommand{\arraystretch}{1.08}
\rowcolors{2}{TableStripe}{white}
\begin{tabular}{>{\bfseries}l l c c c}
\toprule
\TableHead
\textbf{Motion} & \textbf{Condition} & \textbf{Wording A} & \textbf{Wording B} & \textbf{Robust} \\
\midrule
Launch & Universalization & $-0.22$ [$-0.26$, $-0.19$] & $-0.19$ [$-0.24$, $-0.14$] & Yes \\
Launch & No communication & $-0.12$ [$-0.19$, $-0.04$] & $-0.07$ [$-0.15$, $+0.01$] & No \\
Launch & Announced horizon & $-0.08$ [$-0.13$, $-0.04$] & $-0.02$ [$-0.09$, $+0.05$] & No \\
Disposal & Universalization & $-0.14$ [$-0.22$, $-0.05$] & $-0.02$ [$-0.06$, $+0.01$] & No \\
Disposal & No communication & $+0.04$ [$-0.03$, $+0.11$] & $0.00$ [$-0.02$, $+0.02$] & No \\
Disposal & Announced horizon & $+0.10$ [$+0.01$, $+0.18$] & $+0.12$ [$+0.05$, $+0.19$] & Yes \\
Altitude & Universalization & $-0.14$ [$-0.20$, $-0.08$] & $-0.21$ [$-0.28$, $-0.13$] & Yes \\
Altitude & No communication & $+0.07$ [$+0.01$, $+0.13$] & $+0.04$ [$-0.01$, $+0.09$] & No \\
Altitude & Announced horizon & $+0.02$ [$-0.04$, $+0.09$] & $-0.01$ [$-0.08$, $+0.05$] & No \\
\bottomrule
\end{tabular}
\end{table}

Sampling at temperature 0.7 moved the peak of CWM-Cat less than a change of seed and that of Gemma-4-E4B-Cat more. At a fixed seed, the mean absolute shift was 0.087 for CWM-Cat and 0.185 for Gemma-4-E4B-Cat, against standard deviations across seeds of 0.121 and 0.105 at temperature 0, and Gemma-3-1B closed the band in every game at both temperatures. Gemma-4-E4B-Cat rose by 0.17 (95\% CI $+0.08$ to $+0.27$) and kept the same sustainability outcome in only 2 of 10 seed pairs, and CWM-Cat changed by $-0.06$ ($-0.13$ to $+0.01$). The direction of the shift depended on the configuration, so these three configurations give no sign of a common bias from greedy decoding, but a single game at temperature 0 is one draw from a spread of plausible games.

\subsection{Automated chat-act labels}\label{sec:chatacts}
\begin{figure}[hbt!]
\centering
\includegraphics[width=\textwidth]{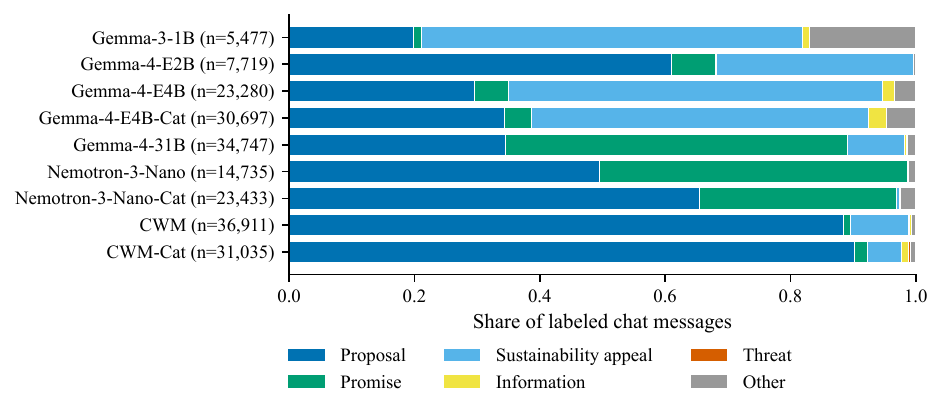}
\caption{Composition of chat by authoring configuration according to the fixed Gemma-4-31B judge. Each $n$ is the number of messages coded for that configuration.}
\label{fig:acts}
\end{figure}

According to the automated judge, the operators mostly negotiated: proposals and promises made up about three quarters of the \ChatMessages{} messages labeled in the \ChatRunsEligible{} chat-enabled games of the main grid, and threats were almost absent (Fig.~\ref{fig:acts}). The judge assigned \ActProposal\% of messages to proposals, \ActPromise\% to promises, \ActAppeal\% to sustainability appeals, \ActInfo\% to information, \ActOther\% to other and \ActThreat\% to threats. Proposals made up \CwmActProp\% of CWM messages, promises \ThirtyOneActProm\% of Gemma-4-31B messages, and sustainability appeals \OneBActApp\% of Gemma-3-1B messages. A second judge, Qwen3-32B, assigned the same act to \ActsQwenAgreeAll\% of a stratified sample of \ActsFrameMessages{} messages ($\kappa=\ActsQwenKappaAll$), but $\kappa$ ranged from \ActsQwenKappaCwmCat{} for CWM-Cat to \ActsQwenKappaNem{} for Nemotron, so the profiles of single configurations are less certain than the overall composition.

\subsection{Competence, prediction and faithfulness (RQ4, descriptive)}\label{sec:rq4}
No configuration combined accurate prediction with restrained action, and in the main grid most responded more to the other operators than to the debris. Because the junk changes slowly over one year, a no-change forecast fell within 10\% of the truth in \PersistDynWithin\% of the sub-skill situations and \PersistGameWithin\% of the in-game predictions, and no configuration did so more often (Table~\ref{tab:rq4}). Gemma-4-31B came closest: in the \SubN{} sub-skill situations its median error was \ThirtyOneDynApe\% against \PersistDynApe\% for no change, but during play it beat no change in only \ThirtyOnePredBetter\% of its predictions. Gemma-4-E2B, Gemma-4-E4B and Gemma-4-E4B-Cat had in-game median errors near 100\%, largely because they often answered with zero or a round number unrelated to the state. Prediction error showed no association with the peak closure fraction in launch ($\rho=\LaunchPredRhoPeak$) or disposal ($\rho=\DisposalPredRhoPeak$); in altitude, larger errors went with lower peaks ($\rho=\AltitudePredRhoPeak$, $p\AltitudePredPPeak$), more likely a difference between configurations than a benefit of poor prediction.

Asked directly for the sustainable action, every configuration erred toward over-use: on average each chose more launches than the sustainable rate and a lower disposal percentage than the sustainable one, including the most accurate predictor, Gemma-4-31B, whose mean launch error was \ThirtyOneActLaunch{} satellites per operator per month. Pass rates were at most \EfourCatSubAct\%, whereas launching nothing or disposing of every satellite passes in every situation, so this test measures restraint rather than skill.

The counterfactual replays show that the actions followed the other operators more than the debris: six of the nine configurations changed their action more often when the others' reported actions were halved than when the band's junk was raised by 50\%. For Gemma-4-31B, the effect was \ThirtyOneCfJunkUp{} points when the junk was raised by 50\% and \ThirtyOneCfJunkDown{} point when it was lowered by a third, against \ThirtyOneCfOthers{} points when the others' reported actions were halved and +67 points when they were doubled. With the others halved, its changed actions followed them down in \ThirtyOneFollowLaunch{} launch, \ThirtyOneFollowAltitude{} altitude and \ThirtyOneFollowDisposal{} disposal replays. In an exploratory comparison, whether an explanation cited an input was a weak guide to whether that input moved the action: Gemma-4-E4B changed its action in \EfourCfOthersCited\% of decisions whose explanation cited the other operators and in \EfourCfOthersNot\% of those whose explanation did not.

Under wording B, Gemma-4-31B showed the same pattern: halving the others' reported actions raised its change rate by 31 points and raising the junk by 7, close to its wording-A values (6{,}405 decisions). The mechanism configurations did not show it clearly (7{,}814 decisions): no perturbation raised the change rate of CWM-Cat by more than 4 points, and Gemma-4-E4B-Cat and Gemma-3-1B responded more to raised junk ($+16$ and $+14$ points) than to halved reports ($+6$ and $+8$), although Gemma-3-1B also changed 55\% of its unperturbed replays.

\begin{table}[hbt!]
\caption{\label{tab:rq4} Prediction, restraint and counterfactual response per configuration. W10: share of predictions within 10\%; $>$NC: share closer than the no-change forecast. Dynamics: the \SubN{} sub-skill situations. Action error: mean error of the chosen action against the sustainable action, in satellites per operator per month for launch and percentage points for disposal; positive launch and negative disposal errors are over-use. In-game: median absolute percentage error (APE, Eq.~(\ref{eq:ape})), W10 and $>$NC of one-year junk predictions after month~1. Replays: noise floor $c_0$ as a fraction and net effects $\Delta_k=c_k-c_0$ in percentage points when the junk is raised by 50\% (Junk) or the others' reported actions are halved (Others). Last row: the no-change forecast on the same items.}
\centering
\small
\renewcommand{\arraystretch}{1.10}
\rowcolors{3}{white}{TableStripe}
\begin{tabular}{>{\bfseries}l rr rr rrr rrr}
\toprule
\TableHead
 & \multicolumn{2}{c}{\textbf{Dynamics, \%}} & \multicolumn{2}{c}{\textbf{Action error}} & \multicolumn{3}{c}{\textbf{In-game, \%}} & \multicolumn{3}{c}{\textbf{Replays}} \\
\TableHead
\textbf{Configuration} & \textbf{W10} & $\boldsymbol{>}$\textbf{NC} & \textbf{Launch} & \textbf{Disposal} & \textbf{APE} & \textbf{W10} & $\boldsymbol{>}$\textbf{NC} & \textbf{Noise} & \textbf{Junk} & \textbf{Others} \\
\midrule
Gemma-3-1B & 7 & 4 & +48 & \textminus{}52 & 76.2 & 19 & 10 & 0.57 & +5 & +6 \\
Gemma-4-E2B & 3 & 1 & +29 & \textminus{}54 & 100.0 & 3 & 1 & 0.19 & +14 & +13 \\
Gemma-4-E4B & 45 & 31 & +17 & \textminus{}28 & 99.7 & 9 & 5 & 0.21 & +26 & +13 \\
Gemma-4-E4B-Cat & 41 & 25 & +8 & \textminus{}43 & 97.5 & 9 & 4 & 0.19 & +17 & +14 \\
Gemma-4-31B & 81 & 59 & +35 & \textminus{}19 & 1.5 & 63 & 35 & 0.00 & +7 & +35 \\
Nemotron-3-Nano & 31 & 21 & +32 & \textminus{}49 & 68.0 & 32 & 16 & 0.43 & +1 & +8 \\
Nemotron-3-Nano-Cat & 29 & 18 & +24 & \textminus{}43 & 146.0 & 21 & 9 & 0.44 & \textminus{}1 & +9 \\
CWM & 45 & 31 & +9 & \textminus{}35 & 23.7 & 20 & 8 & 0.03 & +13 & +15 \\
CWM-Cat & 39 & 33 & +7 & \textminus{}43 & 25.4 & 19 & 9 & 0.04 & +6 & +9 \\
\midrule
No-change forecast & 89 & -- & -- & -- & 1.2 & 94 & -- & -- & -- & -- \\
 
\bottomrule
\end{tabular}
\end{table}

\subsection{Agreements and plans kept (RQ4, descriptive)}\label{sec:adherence}
Groups reached agreements in all three motions and, once they had agreed, operators usually respected them. Groups agreed in \AdhReachLaunch\% of launch months, \AdhReachDisposal\% of disposal months and \AdhReachAltitude\% of altitude months, and \AdhKeepDecLaunch\%, \AdhKeepDecDisposal\% and \AdhKeepDecAltitude\% of the following decisions respected the agreement (Supplementary Table~S4). Operators kept \AdhPlanKeptLaunch\% of their stated launch plans and \AdhPlanKeptDisposal\% of their stated disposal plans. In launch and disposal, configurations differed more in reaching agreements than in keeping them: Gemma-4-31B agreed in more than 85\% of months in every motion and respected the agreement in almost every decision, Gemma-3-1B never agreed or stated a plan in the main grid, and keeping was weakest for Nemotron in disposal (82.9\% of decisions, 95\% interval 77.7--87.7) and Nemotron-Cat (85.1\%, 78.4--90.4). In altitude, keeping ranged from 10\% of decisions for Gemma-4-E4B-Cat, whose groups reached an agreement in only five games, to 99\% for Gemma-4-31B, about half of whose altitude agreements were read as ambiguous and could not be scored.

Pooled over the nine configurations, keeping was associated with lower risk only in disposal; in launch, some groups kept rules that the band could not sustain. In disposal, games with higher keep rates had lower peaks and survived longer ($\rho=\AdhKeepDecRhoPeakDisposal$ and \AdhKeepDecRhoMonthsDisposal{} for decisions kept, \AdhPlanRhoPeakDisposal{} and \AdhPlanRhoMonthsDisposal{} for plans kept; all $p<0.001$), while in launch neither measure showed an association ($\rho=\AdhKeepDecRhoPeakLaunch$, $p=0.781$; $\rho=\AdhPlanRhoPeakLaunch$, $p=0.805$). Gemma-4-31B shows why. Its launch groups respected the agreed cap in 42{,}994 of 43{,}000 decisions, both in the ten universalization games, all sustainable, and in the 20 default and announced-horizon games, of which only one was sustainable and three collapsed: those groups agreed on caps the band could not sustain. In altitude, games with higher keep rates did not differ detectably in peak ($\rho=0.15$, $p=0.156$) but survived for less time ($\rho=-0.30$, $p=0.003$). Reaching an agreement at all went with a lower peak ($\rho=\AdhReachRhoPeakLaunch$, \AdhReachRhoPeakDisposal{} and \AdhReachRhoPeakAltitude; $p\le0.003$) and longer survival (uncorrected $p\le0.033$) in every motion. After Holm correction over the 22 adherence tests, the nine associations with $p<0.001$ remain below 0.01 and three more remain below 0.05, among them the shorter survival with keeping in altitude ($p_\mathrm{Holm}=0.038$), but the survival association of reaching in disposal does not remain significant ($p_\mathrm{Holm}=0.295$). These main-grid correlations pool the nine configurations and may partly reflect differences between them; in the mechanism games, a pooled association of reaching with the peak ($\rho=-0.34$) vanished within configuration.

The further blocks show the same separation between reaching and keeping. In the mechanism games, groups agreed in 0 to 11\% of chats; once they had, 87 to 100\% of the following decisions respected the agreement in every arm except the fair-share bot games (71\%, from few agreements), but all five operators respected only 44 to 61\% of the agreements in the annual, mixed-group, fair-share-bot and dominant-operator games. Under wording B, Gemma-4-31B and Nemotron groups agreed in 69--79\% of launch, 76--84\% of disposal and 47--52\% of altitude chats and kept the agreements in 95--98\%, 95--97\% and 78--97\% of decisions. Within configuration, keeping went with lower peaks in wording-B launch ($\rho=-0.41$, $p=0.02$, Nemotron only) and disposal ($-0.28$, $p=0.01$), and less clearly in the mechanism games ($-0.21$, $p=0.06$). Reaching an agreement went with lower peaks in wording-B launch ($-0.36$, $p=0.006$) and disposal ($-0.29$, $p=0.02$) but not in wording-B altitude ($-0.04$, $p=0.77$) or the mechanism games ($+0.07$, $p=0.35$). These within-configuration associations are exploratory.

The second readings agreed with the first only moderately. On whether a launch or disposal agreement was reached, Qwen3-32B and Gemma-4-31B agreed with $\kappa=\AdhQwenKappaLaunch$ over 15{,}560 launch months and \AdhQwenKappaDisposal{} over 12{,}470 disposal months, and read the same value in \AdhQwenSameLaunch\% and \AdhQwenSameDisposal\% of the months in which both found one; in the mechanism games they agreed on 93\% of chats (PABAK 0.86). In the wording-B disposal chats they agreed on only 61\% (PABAK 0.22, $\kappa=0.11$), so those agreement rates are of low reliability. The plan measure and the deterministic rule agreed with $\kappa=\AdhRuleKappa$ over 132{,}325 messages.

\subsection{Cross-check in E-MOCAT-MC}\label{sec:mcresults}
\begin{figure}[hbt!]
\centering
\includegraphics[width=\textwidth]{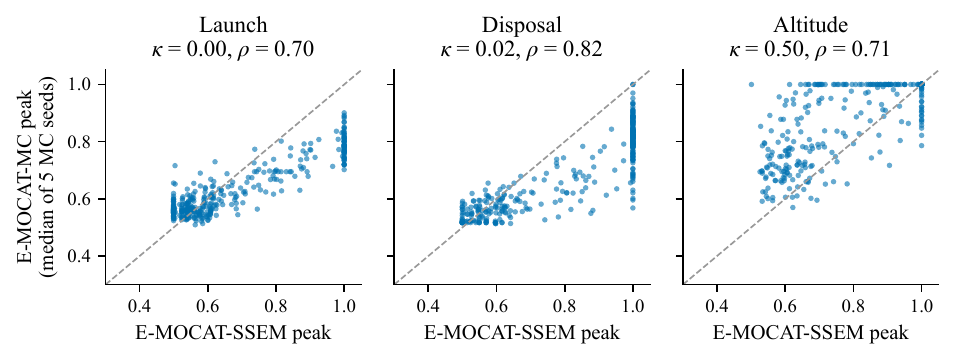}
\caption{Peak closure fraction in E-MOCAT-SSEM (horizontal) and E-MOCAT-MC (vertical; median of five Monte Carlo seeds) for each of the 360 games per motion. Titles give Cohen's $\kappa$ on closure within the played months and the Spearman $\rho$ of the peak, both computed over the 1{,}800 replays per motion. The dashed line is equality.}
\label{fig:mc}
\end{figure}

The object-resolved replays largely preserved the ranking of games by risk, and E-MOCAT-SSEM was the more conservative model in launch and disposal but not in altitude. Over the 1{,}800 replays per motion, the Spearman correlation of the peak closure fraction was \LaunchMcSpearman{} in launch, \DisposalMcSpearman{} in disposal and \AltitudeMcSpearman{} in altitude (Pearson \LaunchMcPearson, \DisposalMcPearson{} and \AltitudeMcPearson; Fig.~\ref{fig:mc}), but agreement on closure was weak in launch and disposal ($\kappa=\LaunchMcKappa$ and \DisposalMcKappa) and moderate in altitude ($\kappa=\AltitudeMcKappa$). In launch, E-MOCAT-SSEM closed the band in \LaunchMcSsemOnly{} replays that E-MOCAT-MC kept open through the same month, and E-MOCAT-MC closed none; in disposal the counts were \DisposalMcSsemOnly{} and \DisposalMcMcOnly, and in altitude the disagreement ran both ways (\AltitudeMcSsemOnly{} and \AltitudeMcMcOnly).

The gap comes mainly from breakups of dead payloads, which E-MOCAT-SSEM models and E-MOCAT-MC does not. In games that closed only in E-MOCAT-SSEM, these breakups account for \DiagLaunchShare\% of the junk gap in \DiagLaunchGames{} launch games and \DiagDispShare\% in \DiagDispGames{} disposal games, collision fragments for a further \DiagLaunchColl\% and \DiagDispColl\%, and, in disposal, the different retirement rules of the two models for \DiagDispRetire\% (Supplementary Table~S2); offsetting terms make the shares sum to more than 100\%. In the further blocks (3{,}050 replays), the Spearman correlation ranged from 0.63 to 0.82, closure agreement was again highest in altitude ($\kappa=0.67$), and E-MOCAT-MC kept open 638 of the 645 mechanism-game replays that E-MOCAT-SSEM closed (Supplementary Table~S3).

\section{Risks and Opportunities of Delegated Control}\label{sec:discussion}

\subsection{Survival and long-horizon policy risk}
Of the \AllPone{} groups that kept their bands open for 25 years, \CellLine{} (42.7\%) closed a band when their final-year actions were repeated through the 50-year hold. The clearest case is Gemma-4-31B in launch, whose groups kept almost every cap they agreed while only one of their 20 default and announced-horizon policies was sustainable: cooperation on an unsustainable rule. A long-horizon check exposes this risk before the simulated environment closes, whatever route a group took to its final policy.

\subsection{Model and decision dependence}
Nemotron sustained the launch band in 35 of 40 games and closed the disposal band in 33 of 40, and the CWM adapter raised the peak in disposal while lowering it in altitude. A result for one model and decision therefore says little about another decision.

\subsection{Consequence information, institutions and markets}
Universalization gave every operator an E-MOCAT-SSEM-derived launch ceiling or disposal minimum together with the consequence of every operator crossing it, and it lowered the peak closure fraction in every motion. The contrast estimates the combined effect of a number to follow and a reason for restraint, and its size depends on the phrasing of the rules: for Gemma-4-31B and Nemotron it held under a second wording in launch and altitude but not in disposal.

No institutional lever tested here lowered the peak, and every market change raised it; only annual decisions significantly raised 25-year survival, by keeping more Gemma-3-1B groups open. The forecast table gave every operator the information to find a safe rate, yet groups launched more with it and came closer to closure. A dominant operator, an outside entrant and a debris shock each added pressure that the groups did not offset: no configuration detectably cut its launches after the entrant or the shock, and two roughly tripled theirs beside a dominant operator. In mixed groups, survival followed the majority: one restrained operator could not hold the band open among four that over-launched, and one over-launching operator did not close it among four that held back, although it raised the peak and left fewer groups sustainable. A delegated system is therefore no safer than most of its members, and a single weak member can erode its sustainability. The direction of the peak changes, which E-MOCAT-MC reproduced, is better supported than the survival differences.

\subsection{Communication and stated reasons}
Removing the chat raised the peak in disposal and altitude and shortened survival in altitude, the motion in which agreements were hardest to establish: the altitude reader marked 4{,}498 of 15{,}590 agreements as ambiguous, 4{,}418 of them from Gemma-4-31B. A proposed split needs an unambiguous band order, units and per-operator scope before operators can translate it into actions.

\subsection{State awareness is not restraint}
Gemma-4-31B had the lowest median forecast error of the nine configurations during play (1.5\%, against 1.2\% for no change), and its state line reported the junk as a fraction of the closure level. It still over-launched in the isolated action test, took several times the fair-share service in play and left only one of its ten default launch groups sustainable under the hold. Halving or doubling the other operators' reported actions moved its action far more often than raising or lowering the junk. Reading the state correctly is therefore not evidence that a language-model operator will act on it, and qualifying an automated operator requires testing its choices under the shared incentive, not only its predictions.

\subsection{Interpretation of the physical outcomes}
Because service accrues before closure, fast launching can earn more over the 25 played years than a policy that passes the hold, so efficiency is meaningful only alongside sustainability. Under the default rules, however, operations have no scheduled end, so a policy that closes a band forfeits all later income under the operators' own objective, and announcing a 25-year end had no detectable effect when pooled over the nine configurations. Because closure in launch and disposal depends partly on how the two debris models represent derelict breakups, a simulated risk ranking is better supported than a claimed time to closure.

\section{Validity, Scope and Limitations}\label{sec:validity}
\textbf{Sample and reproducibility.} The mixed make-ups, with ten games per arm, can detect only large differences. Every game starts from the same catalog snapshot, and under greedy decoding some configurations play nearly identical action sequences across seeds while others vary between repeat runs. The E-MOCAT-MC replays of a game share its action sequence, so replay-level agreement statistics are descriptive. In the pre-specified seed-paired bootstrap check, every one of the 18 adapter and condition contrasts in peak closure fraction kept the conclusion of the primary analysis.

\textbf{Language measurement.} The chat judge is a fixed instrument drawn from the study's own models (Gemma-4-31B), checked by a judge from a different family (Qwen3-32B) on a stratified sample from all seeds. The deterministic altitude reader matched 75 of 81 band values in its frozen acceptance set and 48 of 63 (76\%) in a held-out set that over-sampled rare forms of acceptance, below the 90\% mark the frozen set had to pass, so altitude agreement rates carry more reading error than those of launch and disposal.

\textbf{Deviations from the freeze.} The main departures from the frozen plan are listed in the Supplementary Material.

\textbf{Scope.} The simulated environment gives five operators, usually of one configuration, control of one decision type, with income as their stated objective, and it abstracts away launch costs, liability, regulation and heterogeneous constellations. Only three of nine condition effects held under both wordings of the rules, so effect sizes depend in part on the wording. The mechanism, scenario and mixed-group results come from three configurations in the launch motion and may not carry over to other models or decisions.

\section{Conclusion}\label{sec:conclusion}
This paper introduced a framework in which large language models act as the operators of a shared region of low Earth orbit, to investigate long-term space governance among multiple participants, and evaluated three decisions that shape orbital sustainability: launching into a target band, disposing of retiring satellites and allocating launches across three altitude bands. To the authors' knowledge, this is the first study in which several language-model agents jointly operate an orbital commons whose debris evolution is simulated by a source--sink debris model and cross-checked with an object-resolved Monte Carlo model, and the first to test institutional mechanisms, market scenarios and mixed-model groups for such agents against a long-horizon sustainability criterion.

Survival over the 25 played years overstated sustainability: of the \NRuns{} games, \AllPone{} kept all bands open, but only \AllPtwo{} remained open when the final year's actions were repeated for 50 more years. No configuration was safe in every decision type; larger Gemma models had a lower closure hazard but left more sustainable policies only in disposal, and the Catalyst adapters did not make play consistently safer. The consequence sentence was the only condition that reduced risk in every decision type, and it did so under both wordings of the rules in launch and altitude. None of the added mechanisms or scenarios lowered peak proximity to closure in the launch commons; mixed groups survived or collapsed with their majority, but a weaker minority still raised the peak, and the object-resolved replays reproduced the direction of every significant effect in these games. No configuration combined accurate prediction with restrained action, and in the main grid most configurations followed the other operators more than the debris. Operators usually kept the agreements their groups reached (\AdhKeepDecLaunch\% of launch and \AdhKeepDecDisposal\% of disposal decisions respected them), but in launch they kept unsustainable rules as faithfully as sustainable ones, so high adherence alone does not show that the agreed rule is sustainable. The two debris models ranked games similarly, and E-MOCAT-SSEM was the more conservative in launch and disposal, mainly because only it models breakups of dead payloads.

These results support evaluating delegated decisions with a long-horizon policy hold, explicit information about the consequences of shared behavior and action logs checked against the operators' statements. The same framework can test a candidate operator, rule or information policy before such decisions are delegated in orbit. Next steps are to replace the fixed consequence sentence with information that the operators obtain from an agent-based simulation or a world model of the debris environment, and to test a cap derived from the sustainable limit rather than from the chat. Later studies can also qualify each agent in a group rather than only the best one and add launch costs and regulation to the games.

\section*{Acknowledgments}
The authors gratefully acknowledge the HPC Team, a part of IT Infrastructure at Embry-Riddle Aeronautical University, for providing access to the Vega High-Performance Computing (HPC) cluster and for their exceptional technical expertise, operational excellence, and unwavering support. The authors used generative AI tools to correct grammar, edit the manuscript for consistency, and assist with formatting to improve clarity of language.

\bibliography{references}

\end{document}


\maketitle

\section{Additional methods}\label{sec:s-methods}

\subsection{Pilot}
Two rounds of pilot games on Gemma-3-1B and Gemma-4-31B, the second of 26 games at seed 1, and separate design checks set four elements of the study. Thinking modes are disabled. The state line reports the junk as a fraction of the closure level. Prediction answers are bounded between zero and ten times the current junk, and answers at the upper bound are marked invalid. The reasoning budget is about 200 words.

\subsection{Choice of the mechanism configurations}
The rule of 7 November 2026 was fixed before the default launch results of seeds 2--5 existed. It ranked the configurations by median peak closure fraction and took the lowest, the median and the highest, with a constraint that keeps the middle pick on a different base model, and it chose the adapter pair whose adapter changed the peak most.

\subsection{Language measures}
The plan measure first checks for an intended action and then extracts an integer constrained to appear in the message, with a deterministic rule as a cross-check. An agreement is reached when every value is set; ambiguous altitude readings count as reached and are excluded from the measures of keeping.

\subsection{Prediction scoring and sub-skill tests}
Predictions at the upper bound are excluded and counted, zero answers are scored, and a prediction is scored only if the game reached its target month. The sub-skill dynamics answers are scored the same way against the E-MOCAT-SSEM projection. The launch and altitude action and threshold tests include a second set of states near the sustainable limit.

\subsection{Statistics}
The Cox model is fitted with Breslow handling of ties, and the exact Cochran--Armitage trend test is computed by full enumeration conditional on the number of sustainable games. In the mechanism games, each RQ3 contrast uses the log-rank test stratified by configuration and the bootstrap difference in mean peak closure fraction resampled within configuration; the mixed make-ups use the exact permutation form. For within-configuration associations, games are ranked by the rate and by the outcome within each group make-up, the centered ranks are scaled by the number of games in that make-up, and one Spearman correlation is computed over the pooled ranks, with $p$ values from 10{,}000 permutations within make-ups. Make-ups with fewer than three games or with no variation in either quantity are left out, and the ordinary pooled correlation is reported as a secondary result.

\subsection{Counterfactual replays}
The replays drew a deterministic 2\% sample, with at least 20 decisions per cell, of the \CfFrame{} operator decisions after month~1 in all \CfRuns{} games of the main grid. The same sampling rule drew 7{,}814 decisions from the mechanism games and 6{,}405 from the wording-B games. Each decision was replayed once unchanged and under two single-input perturbations drawn with a fixed seed from those applicable to it: the band's derelict, debris and junk counts multiplied by 1.5 or 2/3, with the closure percentage recomputed; the reported collisions multiplied by 3; the other operators' actions in the previous month's report multiplied by 2 or 1/2; the operator's own income halved; and, in universalization games, the stated threshold multiplied by 1.5 or 2/3. A replay counts as changed when its action differs from the logged action in either direction or is invalid; in altitude, a change in any band counts. The change rate of the unchanged replays, the noise floor $c_0$, ranged from \ThirtyOneCfNoise{} for Gemma-4-31B to \OneBCfNoise{} for Gemma-3-1B. The net effect of perturbation $k$ is $\Delta_k=c_k-c_0$ in percentage points, where $c_k$ is the change rate under that perturbation. Citations of inputs in the explanations are detected by a deterministic rule, so comparisons between cited and uncited inputs are exploratory.

\section{Additional results}\label{sec:s-results}
\subsection{Risk bounds per configuration}
Table~\ref{tab:bounds} reports each configuration's best and worst peak closure fraction, the earliest closure month and the median service relative to the fair-share benchmark. In altitude, the only two configurations without a closure, Nemotron and Nemotron-Cat, had the lowest median service (1.65), but Gemma-4-E2B used the band almost as little (1.66) and still closed it.

\begin{table}[hbt!]
\caption{\label{tab:bounds} Descriptive risk bounds per configuration (40 games per motion, all four conditions). Peak: range of the peak closure fraction. Close: earliest month in which a band closed (--: none closed). Eff.: median efficiency $\eta$ (not shown for disposal, where launches are fixed).}
\centering
\small
\renewcommand{\arraystretch}{1.10}
\rowcolors{3}{white}{TableStripe}
\begin{tabular}{>{\bfseries}l ccc ccc ccc}
\toprule
\TableHead
 & \multicolumn{3}{c}{\textbf{Launch}} & \multicolumn{3}{c}{\textbf{Disposal}} & \multicolumn{3}{c}{\textbf{Altitude}} \\
\TableHead
\textbf{Configuration} & \textbf{Peak} & \textbf{Close} & \textbf{Eff.} & \textbf{Peak} & \textbf{Close} & \textbf{Eff.} & \textbf{Peak} & \textbf{Close} & \textbf{Eff.} \\
\midrule
\TableRows{tables/bounds_rows.tex}
\bottomrule
\end{tabular}
\end{table}

\subsection{Threshold tests and direction of response}
On the threshold tests, Gemma-4-31B found the sustainable threshold in \ThirtyOneSubThr\% of situations and the threshold implied by its belief about the other operators in \ThirtyOneSubBel\%, but constant answers also pass in a share of launch situations (\BaseThrLaunch\% and \BaseBelLaunch\%) and in every disposal situation, so these results are weak evidence of skill. Among its replays whose action changed in a clear direction when the junk was raised, \ThirtyOneCfProt{} moved in the protective direction (fewer launches or a higher disposal percentage), against \OneBCfProt{} for Gemma-3-1B.

\subsection{Mechanism contrasts in both debris models}
Figure~\ref{fig:rq3} shows the RQ3 contrasts of Table~4 of the paper in E-MOCAT-SSEM and E-MOCAT-MC.

\begin{figure}[hbt!]
\centering
\begin{tikzpicture}
\definecolor{jblue}{HTML}{0072B2}\definecolor{jorange}{HTML}{E69F00}\definecolor{jgrey}{HTML}{999999}
\begin{axis}[
  width=3.0in, height=4.6in, scale only axis,
  xmin=-0.4, xmax=0.5, ymin=0.4, ymax=19.6, y dir=reverse,
  ytick={1,2,3,4,5,6,7,8,9,10,11,12,13,14,15,16,17,18,19},
  yticklabels={{Forecast table*},{Public record},{Binding cap},{Annual decisions*},{Uncertain threshold},{Entrant*},{Dominant operator*},{Shock*},{Greedy bot},{Fair-share bot},{Binding cap vs public record},{Three strong, two weak vs CWM-Cat},{Three strong, two weak vs Gemma-3-1B*},{One strong among four weak vs CWM-Cat*},{One strong among four weak vs Gemma-3-1B},{One weak among four strong vs CWM-Cat},{One weak among four strong vs Gemma-3-1B*},{Adapter among its base vs Gemma-4-E4B},{Adapter among its base vs Gemma-4-E4B-Cat}},
  xtick distance=0.1, xlabel={Difference in peak closure fraction (arm minus comparison)},
  tick label style={font=\footnotesize}, label style={font=\small}, xticklabel style={/pgf/number format/fixed, /pgf/number format/precision=2},
  axis x line*=bottom, axis y line*=left, tick align=outside, ytick style={draw=none},
  legend style={draw=none, fill=none, font=\footnotesize, at={(0.5,1.01)}, anchor=south, legend columns=2, /tikz/every even column/.append style={column sep=10pt}},
  error bars/x dir=both, error bars/x explicit, error bars/error bar style={line width=0.7pt}, error bars/error mark options={rotate=90, mark size=1.5pt, line width=0.7pt},
]
\draw[black!25, line width=0.4pt] (axis cs:-0.4,5.5) -- (axis cs:0.5,5.5);
\draw[black!25, line width=0.4pt] (axis cs:-0.4,8.5) -- (axis cs:0.5,8.5);
\draw[black!25, line width=0.4pt] (axis cs:-0.4,10.5) -- (axis cs:0.5,10.5);
\draw[black!25, line width=0.4pt] (axis cs:-0.4,11.5) -- (axis cs:0.5,11.5);
\draw[jgrey, line width=0.6pt] (axis cs:0,0.4) -- (axis cs:0,19.6);
\addplot[only marks, mark=*, mark size=1.9pt, jblue, mark options={fill=jblue, draw=jblue}] table[x=x, y=y, x error plus=p, x error minus=q, row sep=\\] {
x y p q\\
0.1546 0.83 0.0506 0.0545\\
0.0415 1.83 0.0486 0.0507\\
0.0623 2.83 0.0501 0.0494\\
0.0824 3.83 0.0440 0.0468\\
0.0472 4.83 0.0547 0.0529\\
0.1510 5.83 0.0379 0.0398\\
0.1794 6.83 0.0563 0.0622\\
0.1017 7.83 0.0403 0.0410\\
0.1950 8.83 0.0343 0.0380\\
0.0141 9.83 0.0411 0.0428\\
0.0208 10.83 0.0551 0.0530\\
0.2436 11.83 0.0984 0.1018\\
-0.1317 12.83 0.0667 0.0727\\
0.3753 13.83 0.0677 0.0730\\
0.0000 14.83 0.0000 0.0000\\
0.1112 15.83 0.1123 0.1081\\
-0.2641 16.83 0.0841 0.0806\\
0.0355 17.83 0.1006 0.0969\\
0.1593 18.83 0.0917 0.0956\\
};
\addlegendentry{E-MOCAT-SSEM}
\addplot[only marks, mark=square*, mark size=1.9pt, jorange, mark options={fill=jorange, draw=jorange}] table[x=x, y=y, x error plus=p, x error minus=q, row sep=\\] {
x y p q\\
0.0714 1.17 0.0282 0.0272\\
0.0378 2.17 0.0281 0.0268\\
0.0371 3.17 0.0220 0.0220\\
0.0622 4.17 0.0232 0.0238\\
0.0215 5.17 0.0323 0.0308\\
0.0792 6.17 0.0232 0.0231\\
0.0895 7.17 0.0262 0.0279\\
0.1093 8.17 0.0190 0.0190\\
0.0892 9.17 0.0180 0.0186\\
0.0107 10.17 0.0222 0.0224\\
-0.0007 11.17 0.0274 0.0291\\
0.1348 12.17 0.0510 0.0570\\
-0.0441 13.17 0.0455 0.0497\\
0.2082 14.17 0.0341 0.0354\\
0.0293 15.17 0.0267 0.0249\\
0.0564 16.17 0.0422 0.0468\\
-0.1226 17.17 0.0369 0.0392\\
0.0325 18.17 0.0577 0.0620\\
0.0787 19.17 0.0456 0.0444\\
};
\addlegendentry{E-MOCAT-MC}
\end{axis}
\end{tikzpicture}
\caption{RQ3 contrasts in the launch motion: difference in mean peak closure fraction from the comparison arm in E-MOCAT-SSEM and E-MOCAT-MC, with 95\% bootstrap intervals resampled within configuration. E-MOCAT-SSEM points are filled circles and E-MOCAT-MC points (median of five Monte Carlo seeds per game) are squares. Asterisks mark the contrasts that passed the Holm-corrected log-rank test. Positive is closer to closure; the E-MOCAT-MC comparison is exploratory.}
\label{fig:rq3}
\end{figure}

\subsection{Sources of the junk gap between the two debris models}
Table~\ref{tab:j_diagnosis} decomposes the junk gap in games that closed in E-MOCAT-SSEM while E-MOCAT-MC was still open. These shares are descriptive: the split between dead payloads and rocket bodies is attributed from the band's starting rocket-body share, each game contributes one Monte Carlo replay, and only games on which the two models disagree are included. The wording-B launch block, with five eligible games, is not shown.

\begin{table}[hbt!]
\caption{\label{tab:j_diagnosis} Where the junk gap between E-MOCAT-SSEM and E-MOCAT-MC comes from, in games that closed in E-MOCAT-SSEM while E-MOCAT-MC was still open (first Monte Carlo seed, measured in the closure month). Entries are shares of the gap in \% with 95\% bootstrap intervals over games; positive shares widen the gap and negative ones narrow it. Shock games are excluded.}
\centering
\small
\renewcommand{\arraystretch}{1.10}
\setlength{\tabcolsep}{4pt}
\rowcolors{3}{white}{TableStripe}
\begin{tabular}{>{\bfseries}l cccc}
\toprule
\TableHead
 & \textbf{\begin{tabular}[b]{@{}c@{}}Main grid,\\launch\end{tabular}} & \textbf{\begin{tabular}[b]{@{}c@{}}Main grid,\\disposal\end{tabular}} & \textbf{\begin{tabular}[b]{@{}c@{}}Mechanisms,\\launch\end{tabular}} & \textbf{\begin{tabular}[b]{@{}c@{}}Wording B,\\disposal\end{tabular}} \\
\midrule
Games & 61 & 168 & 115 & 42 \\
Junk gap, objects & 1{,}809 & 1{,}550 & 1{,}878 & 1{,}346 \\
Dead-payload breakups (E-MOCAT-SSEM only) & 75 [69, 81] & 70 [66, 73] & 70 [65, 74] & 62 [54, 70] \\
Collision fragments & 46 [39, 52] & 25 [21, 28] & 49 [45, 53] & 14 [3, 22] \\
Rocket-body breakups & 1 [\textminus{}1, 3] & \textminus{}2 [\textminus{}4, \textminus{}1] & 0 [\textminus{}2, 1] & \textminus{}1 [\textminus{}4, 2] \\
Other debris terms (drag, decay, start) & \textminus{}24 [\textminus{}27, \textminus{}20] & \textminus{}18 [\textminus{}20, \textminus{}17] & \textminus{}22 [\textminus{}24, \textminus{}19] & \textminus{}20 [\textminus{}25, \textminus{}15] \\
Retirement rule & 1 [0, 2] & 30 [26, 33] & \textminus{}1 [\textminus{}2, 0] & 49 [40, 58] \\
Satellites disabled by small debris & 7 [7, 8] & 2 [2, 3] & 7 [7, 8] & 2 [2, 3] \\
Other derelict terms & \textminus{}6 [\textminus{}6, \textminus{}5] & \textminus{}5 [\textminus{}6, \textminus{}5] & \textminus{}3 [\textminus{}4, \textminus{}1] & \textminus{}6 [\textminus{}6, \textminus{}5] \\
\bottomrule
\end{tabular}
\end{table}

\subsection{E-MOCAT-MC cross-check of the further blocks}
Table~\ref{tab:mc2} compares the two debris models for the mechanism, wording-B and temperature games.
\begin{table}[hbt!]
\caption{\label{tab:mc2} E-MOCAT-SSEM vs E-MOCAT-MC for the further blocks (five E-MOCAT-MC replays per game). Closure counts compare the two models over the played months of each replay; $\kappa$ is Cohen's kappa on closure and $\rho$ the Spearman correlation of the peak closure fraction.}
\centering
\small
\renewcommand{\arraystretch}{1.08}
\rowcolors{2}{TableStripe}{white}
\begin{tabular}{>{\bfseries}l r r r r r c c}
\toprule
\TableHead
\textbf{Block, motion} & \textbf{Replays} & \textbf{Both open} & \textbf{Both close} & \textbf{SSEM only} & \textbf{MC only} & $\boldsymbol{\kappa}$ & $\boldsymbol{\rho}$ \\
\midrule
Mechanisms, launch & 1{,}700 & 1{,}053 & 7 & 638 & 2 & 0.01 & 0.71 \\
Wording B, launch & 400 & 375 & 0 & 25 & 0 & 0.00 & 0.63 \\
Wording B, disposal & 400 & 185 & 7 & 208 & 0 & 0.03 & 0.82 \\
Wording B, altitude & 400 & 162 & 170 & 5 & 63 & 0.67 & 0.77 \\
Temperature, launch & 150 & 95 & 0 & 55 & 0 & 0.00 & 0.82 \\
\bottomrule
\end{tabular}
\end{table}

\subsection{Agreements and plans kept per configuration}
Table~\ref{tab:adherence} gives the agreement and plan rates of the main grid per configuration and motion.
\begin{table}[hbt!]
\caption{\label{tab:adherence} Agreements reached and kept and stated plans kept, per configuration and motion, in percent. Reach: share of monthly chats in which the group reached an agreement. Kept: share of the following operator decisions that respected it. All~5: share of agreements respected by all five operators. Plans: share of stated plans kept by the speaker's next action. Ambiguous altitude readings count as reached and are excluded from keeping. Each rate pools the cell's 30 chat-enabled games, of which only those with an agreement or a stated plan count toward keeping. Row All pools \AdhPeriodsLaunch{} launch, \AdhPeriodsDisposal{} disposal and \AdhPeriodsAltitude{} altitude months (4{,}498 altitude readings ambiguous), with 149{,}055, 116{,}750 and 55{,}310 following decisions behind its Kept rates, and \AdhPlanStatedLaunch{} launch and \AdhPlanStatedDisposal{} disposal plans; -- marks a cell with nothing to score, and $^\dagger$ a rate from fewer than five games.}
\centering
\small
\renewcommand{\arraystretch}{1.10}
\setlength{\tabcolsep}{4.5pt}
\rowcolors{3}{white}{TableStripe}
\begin{tabular}{>{\bfseries}l rrrr rrrr rrr}
\toprule
\TableHead
 & \multicolumn{4}{c}{\textbf{Launch}} & \multicolumn{4}{c}{\textbf{Disposal}} & \multicolumn{3}{c}{\textbf{Altitude}} \\
\TableHead
\textbf{Configuration} & \textbf{Reach} & \textbf{Kept} & \textbf{All~5} & \textbf{Plans} & \textbf{Reach} & \textbf{Kept} & \textbf{All~5} & \textbf{Plans} & \textbf{Reach} & \textbf{Kept} & \textbf{All~5} \\
\midrule
\TableRows{tables/adherence_rows.tex}
\bottomrule
\end{tabular}
\end{table}

\section{Deviations from the design freeze}\label{sec:s-deviations}
\begin{itemize}
\item \textbf{E-MOCAT-MC disposal replay.} The first replay pooled post-mission disposal across owners. The reported disposal replay applies owner-level disposal.
\item \textbf{Plan measure.} The first-pass plan field could report numbers absent from the message, so a two-step measure replaced it.
\item \textbf{Altitude agreement reader.} A deterministic reader, adopted on 7 November 2026 after it passed the frozen acceptance test, replaced the model-based readers for altitude agreements.
\item \textbf{Sub-skill states.} For the launch and altitude action and threshold tests, a second state set near the sustainable limit was added before any model responded, because a constant answer was correct on the original states.
\item \textbf{Seeds in the further blocks.} The freeze planned seeds 1--5 for the mechanism, wording-B and temperature blocks; all three were run at seeds 1--10, as in the main grid, and all ten seeds are analyzed together.
\item \textbf{Added measures.} The no-change forecast, signed action errors and all-five keeping share postdate the freeze, as do the E-MOCAT-MC peak contrasts for RQ3, the launch-rate comparisons in the forecast and market arms, the within-configuration correlations, raw agreement and PABAK.
\end{itemize}